\documentclass[11pt,a4paper]{article}

\usepackage[utf8]{inputenc}
\usepackage[T1]{fontenc}
\usepackage{lmodern}

\usepackage[
    margin=27mm
]{geometry}

\usepackage{amsmath,amssymb,amsthm}
\usepackage{mathtools}

\usepackage{graphicx}
\usepackage{booktabs}

\usepackage{microtype}

\usepackage{url}
\usepackage[
    colorlinks=true,
    linkcolor=black,
    citecolor=black,
    urlcolor=blue
]{hyperref}

\usepackage{cite}

\theoremstyle{definition}

\theoremstyle{remark}

\title{
\textbf{Shortest-Path Multiplicity as a Routing Design Space:}\\
\textbf{Theory and Low-Entropy Navigation in Hyperbolic Complex Networks}
}

\author{
Dániel Ficzere
\quad
Attila Frankó
\quad
Gergely Hollósi
\quad
József Bíró\thanks{Corresponding author: \texttt{biro@tmit.bme.hu}}
\\[0.8em]
\small Budapest University of Technology and Economics\\
\small Faculty of Electrical Engineering and Informatics\\
\small Department of Telecommunications and Artificial Intelligence\\
\small Műegyetem rkp. 3., H-1111 Budapest, Hungary
}

\begin{document}
\date{}
\maketitle

\begin{abstract}
Shortest-path routing in complex networks often admits multiple equal-length
alternatives, yet deterministic implementations typically resolve this
multiplicity through implicit tie-breaking. We show that exposing all
shortest-path-compatible next hops provides an exact parametrization of the
complete deterministic destination-based hop-by-hop shortest-path design
space. We exploit this freedom through a greedy-conform shortest-path (GCSP)
rule, which selects the hyperbolically closest admissible next hop and thus
combines geometric destination awareness with an exact shortest-path
guarantee. Experiments on several ensembles of hyperbolic complex networks
show that GCSP combined with angular node ordering consistently yields
substantially lower mean first-order forwarding entropy than conventional
deterministic shortest-path selection, with reductions approaching an order
of magnitude in the investigated settings. These results show that much of
the orderliness associated with greedy navigation can be recovered without
abandoning shortest-path routing.
\end{abstract}


\bigskip
\pagebreak
\tableofcontents

\newpage

% ================================================================
\section{Introduction}
\label{sec:introduction}
% ================================================================

Hop-by-hop routing is one of the fundamental mechanisms by which paths are realized in communication and complex networks. Once a destination ordering and a routing policy are fixed, the forwarding behavior of a node can be represented as a string of next-hop identifiers, i.e., as its forwarding  information base (FIB). The structural regularity of such forwarding strings is directly related to their predictability and potential compressibility. In our previous work, we showed that this regularity is not determined by network topology alone: an appropriate ordering of node identifiers can substantially reduce the first-order entropy of shortest path forwarding patterns in hyperbolic complex networks \cite{ficzere2024orderliness,ficzere2023tsp}. In particular, ordering nodes according to their angular coordinates in the hyperbolic embedding groups topologically and geometrically related destinations into contiguous regions of the address space.

An even stronger ordering effect was observed for greedy navigation. When the
same angular ordering is applied, greedy forwarding strings can exhibit
first-order entropy far below that of conventional shortest-path routing
\cite{ficzere2025greedy}. This observation raises a natural question. Is the
remaining entropy gap an inherent consequence of requiring shortest paths, or
does it partly originate from the particular way shortest-path alternatives
are selected?

This distinction is important because shortest paths are generally not unique
in complex networks. Recent results indicate that shortest-path multiplicity
is not merely an exceptional degeneracy of particular graph instances, but can
be an intrinsic structural property of evolving networks. Vazquez
\cite{vazquez2026} showed that average shortest-path multiplicity can increase
with network size, that local network evolution rules systematically promote
this multiplicity, and that the effect is associated with the emergence of
network communities. The same study reports substantial shortest-path
multiplicity in several classes of real networks, including Internet
Autonomous-System, protein-interaction, and scientific co-authorship networks.
Thus, multiple shortest paths may constitute a naturally occurring resource
rather than an algorithmic nuisance that merely needs arbitrary
tie-breaking.

The end-to-end number of shortest paths between two nodes and the local routing
freedom available at a particular forwarding node are not identical. Several
shortest paths may share the same first hop. For hop-by-hop routing, the
relevant local object is instead the set
\begin{equation}
\mathcal{H}(u,t)
=
\left\{
w\in N_G(u):
d_G(w,t)=d_G(u,t)-1
\right\},
\label{eq:intro-nhset}
\end{equation}
containing all neighbors of $u$ that can serve as the next hop of a shortest
path toward destination $t$. Nevertheless, high end-to-end shortest-path
multiplicity provides the structural substrate from which such local
next-hop alternatives can arise. This makes the explicit exploitation of
shortest-path multiplicity particularly relevant in complex networks where
multiple routes are structurally abundant.

Conventional deterministic shortest-path implementations usually collapse
these alternatives into a single route through an implicit tie-breaking
mechanism. Node identifiers, neighbor enumeration, or another global ordering
can therefore indirectly influence which shortest path is selected. Our
earlier entropy studies effectively observed the forwarding system resulting
from such a deterministic selection. In the present work, we instead expose
the set $\mathcal{H}(u,t)$ explicitly and treat the selection of an element of
this set as an additional routing-design degree of freedom. Since every
selected next hop decreases the remaining graph distance to the destination
by exactly one, any such selection preserves hop-count shortest-path routing.

We then ask whether this additional degree of freedom can be used to inherit
part of the structural orderliness of greedy navigation without sacrificing
the shortest-path property. To this end, we introduce a
\emph{greedy-conform shortest-path} (GCSP) rule. Rather than selecting the
geometrically closest neighbor without restriction, as in ordinary greedy
routing, GCSP first restricts the candidates to
$\mathcal{H}(u,t)$ and then selects the candidate that is closest to the
destination in the hyperbolic metric:
\begin{equation}
f_{\mathrm{GCSP}}(u,t)
=
\arg\min_{w\in\mathcal{H}(u,t)}
d_H(w,t).
\label{eq:intro-gcsp}
\end{equation}
GCSP can therefore be interpreted as a greedy geometric preference projected
onto the shortest-path-compatible next-hop set. It preserves exact
shortest-path forwarding while using the embedding to resolve shortest-path
multiplicity in a destination-aware manner.

Our numerical results show that this distinction has a pronounced effect on
forwarding-string structure. In hyperbolic networks, direct geometric
resolution of shortest-path multiplicity combined with angular node ordering
substantially reduces first-order FIB entropy compared with conventional
ordering-induced shortest-path selection. In a representative network with
$N=1000$ nodes, the mean first-order entropy decreases from approximately
$0.46$ for the conventional shortest-path system to approximately $0.05$ for
GCSP under angular ordering, approaching the very low entropy previously
observed for greedy navigation. At the same time, the zero-order entropy of
the GCSP system is unchanged by a consistent relabeling of the same physical
routing system, while its first-order entropy changes dramatically. This
separates next-hop frequency effects from the sequential organization induced
by angular ordering and indicates that the observed gain is fundamentally a
gain in forwarding-pattern orderliness.

The main contributions of this work are as follows:
\begin{itemize}

    \item We expose \emph{shortest-path multiplicity as an explicit routing
    design space} for hop-by-hop navigation. We formulate the multi-valued
    shortest-path FIB through the admissible next-hop sets
    $\mathcal{H}(u,t)$ and distinguish indirect, ordering-induced
    shortest-path selection from direct selection among all admissible
    next hops.

    \item We introduce \emph{greedy-conform shortest-path routing}, which
    resolves shortest-path multiplicity by selecting the hyperbolically
    closest admissible next hop. The method incorporates the destination-aware
    geometric preference of greedy navigation while retaining an exact
    shortest-path guarantee.

    \item We evaluate the resulting forwarding systems using zero- and
    first-order FIB entropy under random and hyperbolic angular node
    orderings. The results demonstrate that explicit geometric resolution of
    shortest-path multiplicity can reduce first-order entropy dramatically and
    can bring shortest-path forwarding patterns close to the orderliness of
    greedy navigation without abandoning shortest paths.

\end{itemize}

% ================================================================
\section{Background and Related Work}
\label{sec:background}
% ================================================================

\subsection{Hop-by-Hop Shortest-Path Routing and Forwarding Strings}
\label{sec:background-hbh}

Hop-by-hop destination-based routing remains the basic forwarding paradigm
of packet-switched networks. A packet carries the address of its destination,
and at every intermediate node a local forwarding function maps this
destination to an outgoing port or, equivalently, to a next-hop neighbor.
Thus, routing state is distributed across the network, and successful
end-to-end forwarding emerges from the sequence of local decisions taken by
the nodes along the route. The scalability implications of maintaining such
distributed forwarding state have motivated a long line of research ranging
from hierarchical and compact routing to information-theoretic
characterizations of forwarding-table memory
\cite{kleinrock1977hierarchical,gavoille1996memory,krioukov2007compact,thorup2001compact}.

A particularly useful representation for studying forwarding state was
introduced in our earlier work on the memory requirement of hop-by-hop
routing~\cite{korosi2020memory}. Let $G=(V,E)$ be a connected graph with
$|V|=N$, and suppose that the nodes are assigned globally unique identifiers
from $\{1,\ldots,N\}$. For a node $u$, a deterministic destination-based
routing policy defines a local forwarding function
\begin{equation}
    f_u:\{1,\ldots,N\}\rightarrow N_G(u),
\end{equation}
where $f_u(t)$ is the next-hop neighbor used by $u$ for packets destined to
node $t$. Once the destinations are listed according to their identifiers,
the forwarding function can be represented as the sequential string
\begin{equation}
    F_u=
    \bigl(
        f_u(1),f_u(2),\ldots,f_u(N)
    \bigr).
    \label{eq:fib-string-background}
\end{equation}
Our earlier formulation used locally assigned output-port identifiers as
the symbols of this string~\cite{korosi2020memory}; here we use the
corresponding next-hop node identifiers, which is equivalent up to a
one-to-one relabeling of the local forwarding alphabet.

This string representation exposes structure that is hidden in the usual
tabular view of a FIB. If destinations appearing close to each other in the
identifier space tend to use the same, or predictably related, next hops,
then the forwarding string contains substantial sequential regularity.
Conversely, if next-hop symbols are strongly interleaved across neighboring
destination identifiers, the string is less ordered.

The regularity of such forwarding strings can be quantified using empirical
entropy. Zero-order entropy captures only the empirical frequency
distribution of next-hop symbols, whereas first-order entropy additionally
reflects sequential predictability by conditioning each forwarding symbol on
its immediate predecessor. Consequently, two forwarding strings with the
same next-hop frequencies have identical zero-order entropy but may have very
different first-order entropy if one exhibits substantially stronger local
ordering. Lower first-order entropy therefore indicates a more orderly and
potentially more compressible forwarding representation. The exact
definitions used in our experiments are given in
Section~\ref{sec:entropy-measures}.

This observation connects address-space design directly to forwarding-table
compressibility: the ordering of node identifiers does not merely name
destinations, but can encode information about network structure into their
relative positions. In~\cite{korosi2020memory}, this principle was formalized
as an address-space optimization problem in which a single global permutation
of node identifiers is sought so as to reduce higher-order empirical entropy
across the network. For several structured graph families and realistic
network models, topology-aware node orderings were shown to yield
substantially more compressible forwarding strings than arbitrary address
assignments.

Shortest-path routing provides the principal routing policy considered in
the present work. In an unweighted graph, a valid hop-by-hop shortest-path
system must forward every packet through a neighbor whose graph distance to
the destination is exactly one hop smaller than that of the current node.
Repeated application of such local decisions yields an exact minimum-hop
route. Importantly, however, shortest paths need not be unique. A node may
have several neighbors that all satisfy the same shortest-path condition for
a given destination. Conventional deterministic routing resolves this
ambiguity through some tie-breaking mechanism and consequently exposes only
one forwarding function $f_u$. From the viewpoint of the forwarding-string
model, however, different resolutions of these equal-cost alternatives can
produce different strings even though all of them realize exact shortest-path
routing.

This distinction is central to the present paper. Previous work on routing
entropy largely treated the routing policy---and hence the destination-to-
next-hop assignment---as fixed, and optimized the representation primarily
through the node address space
\cite{korosi2020memory,ficzere2024orderliness}.
Here we retain the same destination-based hop-by-hop forwarding model but
explicitly expose the additional degree of freedom created by non-unique
shortest paths. We therefore consider two complementary design dimensions:
the selection of a deterministic next hop from the available
shortest-path-compatible alternatives, and the ordering of destinations in
the forwarding string. The next subsection reviews how shortest-path
multiplicity is traditionally exploited in equal-cost routing and positions
our use of this freedom relative to that literature.

% \subsection{Hyperbolic Complex Networks and Angular Ordering}

% Hyperbolic geometry provides a natural representation of many heterogeneous
% complex networks \cite{krioukov2010,boguna2010}. In polar coordinates, angular
% proximity captures similarity, while radial position reflects hierarchy or
% popularity. Our earlier work showed that angular node ordering is an effective
% heuristic for producing low-entropy forwarding strings
% \cite{ficzere2024orderliness,ficzere2023tsp}.

\subsection{Shortest-Path Multiplicity and Equal-Cost Routing}
\label{sec:background-sp-multiplicity}

Shortest paths in a graph are generally not unique. Even when the routing
metric and the source--destination pair are fixed, several paths may attain
the same minimum cost, and an intermediate node may therefore have multiple
next-hop neighbors that are all compatible with shortest-path forwarding.
This phenomenon is routinely exposed by link-state routing protocols and is
the basis of Equal-Cost Multi-Path (ECMP) routing. In particular, OSPF and
IS-IS can maintain multiple equal-cost next hops toward the same destination,
leaving the forwarding plane with the task of selecting among the available
alternatives~\cite{rfc2991,rfc2992}.

The conventional motivation for retaining multiple equal-cost routes is
primarily operational. ECMP can distribute traffic across redundant
shortest paths, improve utilization of parallel resources, and provide
additional robustness against link or next-hop changes. Practical
implementations commonly select among the available next hops according to
packet- or flow-dependent rules, for example using hashing, in order to
balance load while avoiding excessive packet reordering
\cite{rfc2991,rfc2992}. Accordingly, a substantial body of work studies
equal-cost routing from a traffic-engineering perspective, where link weights
and traffic splitting are jointly or indirectly optimized to improve network
utilization~\cite{chiesa2017traffic}.

The present work uses the same underlying shortest-path multiplicity in a
different way. We do not aim to split traffic among several equal-cost paths.
Instead, for every node--destination pair we select a single deterministic
next hop from the set of shortest-path-compatible alternatives. The result is
therefore an ordinary destination-based hop-by-hop routing system with one
well-defined forwarding decision per destination. Shortest-path multiplicity
is treated not as a mechanism for distributing traffic, but as a
\emph{routing design space}: different deterministic resolutions of the
same local equal-cost alternatives generate different global forwarding
systems while preserving exactly the same minimum-hop path-length guarantee.

This viewpoint is especially relevant from an information-theoretic
perspective. Once several admissible next hops exist for a destination,
different choices may alter both the frequency distribution and the
sequential arrangement of next-hop symbols in the corresponding forwarding
string. Thus, two routing systems may realize equally short paths between
all node pairs and nevertheless have substantially different forwarding-table
entropy. In this sense, shortest-path degeneracy constitutes a structural
degree of freedom that is invisible if shortest-path routing is represented
by only one arbitrarily tie-broken shortest-path tree.

An early indication of this effect appeared in our previous analysis of the
memory requirement of hop-by-hop routing~\cite{korosi2020memory}. There,
shortest-path routing was evaluated on several graph families containing
large numbers of non-unique minimum-hop paths, including grids, torii, and
hypercubes. The resulting entropy bounds were shown to depend strongly on
how equal-cost next hops were selected. For example, in hypercubes a
carefully selected set of shortest-path next hops yields a strongly skewed
next-hop distribution and a small constant zero-order entropy, whereas random
selection distributes destinations much more evenly over the available ports
and leads to considerably larger entropy. The numerical evaluations in that
work deliberately used random shortest-path tie breaking as a conservative
choice, while noting that an appropriate selection of next hops could further
reduce routing entropy.

The current study takes this observation as a starting point and makes the
selection freedom itself an explicit object of investigation. Rather than
considering only optimistic and random choices for particular graph families,
we characterize the complete set of locally admissible shortest-path next
hops and ask how this freedom can be systematically exploited to construct
low-entropy destination-based routing systems. As shown in
Section~\ref{sec:sp-multiplicity}, any deterministic choice of one
distance-decreasing next hop for every node--destination pair produces a
loop-free, suffix-consistent shortest-path routing system. Consequently,
shortest-path multiplicity gives rise to a potentially very large family of
valid hop-by-hop routing systems, even though all members of this family
provide exactly the same hop-count optimality.

A further distinction concerns the mechanism used to resolve multiplicity.
A conventional implementation may apply a fixed deterministic ordering to
equal-cost alternatives, thereby selecting, for example, the lowest-ranked
next hop. Such a rule couples all local choices through a single global
ordering and explores only a restricted subset of the possible deterministic
shortest-path systems. In contrast, a destination-dependent selection rule
can choose independently among the locally admissible alternatives for each
destination and can therefore exploit a substantially richer design space.
The distinction between these two forms of shortest-path selection is
formalized in Section~\ref{sec:sp-multiplicity}.

Our objective is thus complementary to traditional ECMP and traffic
engineering. ECMP asks how multiple equal-cost routes should be \emph{used}
to distribute traffic; here we ask which single deterministic member of the
equal-cost shortest-path family should be \emph{selected} so that the
resulting forwarding representation becomes structurally regular. The
hyperbolic geometry introduced next provides a natural source of information
for making this selection.

\subsection{Hyperbolic Complex Networks and Angular Ordering}
\label{sec:background-hyperbolic}

Hyperbolic geometry has become a widely used framework for modeling,
embedding, and navigating complex networks. Its relevance originates from the
fact that two characteristic properties of real complex networks---strong
degree heterogeneity and clustering---emerge naturally from an underlying
negatively curved metric space~\cite{krioukov2010hyperbolic}. In this
representation, each node $u$ is assigned polar coordinates
\begin{equation}
    (r_u,\theta_u),
\end{equation}
where the radial and angular dimensions have distinct structural
interpretations.

The radial coordinate is associated with node popularity or hierarchical
position. Nodes with smaller $r_u$ lie closer to the center of the hyperbolic
disk and tend to become higher-degree, more central nodes, whereas nodes near
the boundary are typically more peripheral. The angular coordinate represents
similarity: nodes with nearby angular positions tend to have related structural
roles and are more likely to be connected. This popularity--similarity
interpretation has been developed further in growing hyperbolic network models,
where network formation can be understood as a competition between radial
popularity and angular similarity~\cite{papadopoulos2012popularity}.

For two nodes $u$ and $v$ with coordinates $(r_u,\theta_u)$ and
$(r_v,\theta_v)$, their hyperbolic distance is determined by the hyperbolic
law of cosines,
\begin{equation}
    \cosh d_H(u,v)
    =
    \cosh r_u \cosh r_v
    -
    \sinh r_u \sinh r_v
    \cos\Delta\theta_{uv},
    \label{eq:hyperbolic-distance}
\end{equation}
where
\begin{equation}
    \Delta\theta_{uv}
    =
    \pi-
    \left|
        \pi-
        |\theta_u-\theta_v|
    \right|
\end{equation}
is the angular separation on the circle. Hyperbolic distance therefore
combines popularity and similarity into a single metric: nodes are close when
they are sufficiently central, sufficiently similar, or both.

A canonical generative model connects two nodes whenever their hyperbolic
distance does not exceed a threshold $R$,
\begin{equation}
    \{u,v\}\in E
    \quad\Longleftrightarrow\quad
    d_H(u,v)\leq R,
    \label{eq:hard-hyperbolic-rule}
\end{equation}
which produces sparse, clustered networks with heterogeneous degree
distributions~\cite{krioukov2010hyperbolic}. The radial coordinates may be
sampled according to
\begin{equation}
    \rho(r)
    =
    \frac{\alpha\sinh(\alpha r)}
         {\cosh(\alpha R)-1},
    \qquad
    0\leq r\leq R,
    \label{eq:radial-density}
\end{equation}
while angular coordinates are drawn uniformly from $[0,2\pi)$. The parameter
$\alpha$ controls the radial concentration and, consequently, the degree
heterogeneity of the generated network. Smaller values of $\alpha$ place a
larger fraction of nodes toward the interior of the disk, creating a more
pronounced high-degree core and a heavier-tailed degree distribution; larger
values concentrate nodes closer to the boundary and yield a less heterogeneous
topology. For the standard model, the corresponding asymptotic degree
distribution follows
\begin{equation}
    P(k)\sim k^{-(2\alpha+1)}.
\end{equation}
This dependence is used later to vary structural heterogeneity independently,
to a large extent, of mean network density.

Hyperbolic embeddings are also closely related to network navigation.
Empirical Internet maps and synthetic hyperbolic models exhibit strong
congruence between network topology and the underlying metric geometry,
making hyperbolic distance a useful local indicator of progress toward a
destination~\cite{boguna2010sustaining,voitalov2017geohyperbolic}. This
property is central to the GCSP construction introduced later: hyperbolic
distance is not used to relax the shortest-path constraint, but to choose
among next hops that are already known to preserve it.

The angular coordinate provides a second way to exploit the same latent
geometry. Given a hyperbolic embedding, the nodes can be assigned identifiers according to increasing angular position,
\begin{equation}
    \theta_{\pi^{-1}(1)}
    \leq
    \theta_{\pi^{-1}(2)}
    \leq
    \cdots
    \leq
    \theta_{\pi^{-1}(N)}.
    \label{eq:angular-ordering-background}
\end{equation}
We refer to this permutation as \emph{angular ordering}. Since angular
proximity encodes similarity, destinations occupying neighboring positions in
this ordering are also likely to be structurally and geometrically related.
From the forwarding-string viewpoint of
Section~\ref{sec:background-hbh}, angular ordering therefore provides a
natural geometry-informed address space: if geometrically similar
destinations tend to use the same or related next hops, their forwarding
symbols become locally clustered instead of being interleaved throughout the
FIB.

Our earlier work confirmed this effect empirically. Ordering node identifiers
according to hyperbolic angular coordinates substantially reduces the
first-order entropy of forwarding strings compared with random node
orderings~\cite{ficzere2024orderliness}. This observation is consistent with
the more general information-theoretic view that topology-aware address spaces
can expose latent structure in forwarding tables and thereby improve their
predictability and compressibility~\cite{korosi2020memory}. The hyperbolic
setting is particularly attractive because the embedding supplies such an
ordering directly, without solving a separate global combinatorial
address-space optimization problem.

It is important to distinguish this ordering effect from the path-selection
problem studied in the present paper. Angular ordering rearranges the
destination and next-hop labels in the forwarding representation. By itself,
it does not provide additional shortest-path alternatives. Shortest-path
multiplicity, in contrast, changes the set of admissible physical forwarding
systems. The central question is therefore whether these two independent
degrees of freedom can reinforce each other: geometry-aware shortest-path
selection may first align physical forwarding decisions with the hyperbolic
structure, after which angular ordering may expose that alignment as
sequential regularity in the forwarding strings. The next subsection reviews
greedy navigation, for which this geometric alignment is particularly strong,
and which motivates the GCSP selection rule developed later.

\subsection{Greedy Navigation and Routing Entropy}
\label{sec:background-greedy}

A particularly direct way to exploit a geometric embedding for packet
forwarding is \emph{greedy navigation}. Given a destination $t$, a node $u$
forwards the packet to the neighbor that is geometrically closest to $t$,
\begin{equation}
    g(u,t)
    =
    \arg\min_{w\in N_G(u)}
    d_H(w,t),
    \label{eq:greedy-background}
\end{equation}
with deterministic tie breaking if needed. This rule is entirely local once
the coordinates of the destination and the neighbors are known: it does not
require the computation or storage of end-to-end paths. Hyperbolic embeddings
are particularly well suited to such forwarding because their metric structure
is strongly congruent with the topology of many complex networks. In
hyperbolic models of the Internet and related network classes, greedy
navigation can therefore achieve high delivery success and low path stretch
using only geometric information
\cite{boguna2010sustaining,krioukov2010hyperbolic,voitalov2017geohyperbolic}.

The geometric behavior of greedy routing is also closely related to shortest
paths. In hyperbolic complex networks, successful greedy routes tend to follow
the underlying hyperbolic geodesic toward the destination and frequently remain
close to topological shortest paths. Nevertheless, greedy forwarding and
shortest-path routing impose fundamentally different constraints. Greedy
navigation always chooses the geometrically closest neighbor, regardless of
whether that step decreases the remaining graph distance by exactly one hop.
Consequently, a greedy route can be longer than the corresponding minimum-hop
path and, in a network that is not fully greedily navigable, may even terminate
at a local minimum. Exact shortest-path routing, in contrast, guarantees
minimum hop count but is restricted to next hops that decrease the graph
distance to the destination.

This difference makes greedy navigation an informative reference for the
present work. Although it does not provide the same path-length guarantee, its
forwarding decisions are strongly aligned with the latent geometry of the
network. In particular, destinations that are close in angular space often
induce similar local forwarding decisions. When such destinations are also
placed close to each other in the identifier space through angular ordering,
this geometric coherence becomes visible as long regular regions in the
forwarding strings.

Our previous work investigated this phenomenon from an information-theoretic
perspective and showed that greedy forwarding combined with angular node
ordering can produce exceptionally low first-order routing entropy
\cite{ficzere2025greedy}. The effect is substantially stronger than what can
generally be inferred from next-hop frequencies alone: angular ordering exposes
sequential correlations between forwarding decisions, making the next-hop
symbol at one destination highly predictive of the symbols appearing at nearby
destination positions. This observation extends the earlier forwarding-string
view of routing memory, where topology-aware address spaces were shown to
increase forwarding-table regularity and compressibility
\cite{korosi2020memory}.

The resulting picture suggests that the low entropy of greedy routing is not
accidental. Hyperbolic distance provides a destination-dependent geometric
preference among neighboring nodes, while angular ordering arranges similar
destinations consecutively in the forwarding representation. The two
mechanisms therefore act on complementary dimensions: the former organizes
the physical forwarding decisions, whereas the latter organizes their
sequential representation.

Greedy navigation, however, obtains this orderliness by allowing the geometric
criterion to determine the forwarding path without an exact shortest-path
constraint. This raises the central question addressed in the present paper:
\emph{can much of the geometric orderliness of greedy navigation be recovered
while retaining exact hop-count shortest paths?} If several shortest-path
compatible next hops are available, one may select among them according to
their geometric proximity to the destination. Such a rule would preserve the
shortest-path guarantee while locally imitating the decision made by greedy
navigation.

This observation motivates the Greedy-Conform Shortest-Path (GCSP) rule
introduced in Section~\ref{sec:gcsp}. GCSP restricts every forwarding decision
to the admissible shortest-path next-hop set, but within that set selects the
neighbor that is hyperbolically closest to the destination. Greedy navigation
thus serves throughout this paper not as a competing shortest-path algorithm,
but as an external geometric reference indicating how strongly structured a
forwarding system can become when its routing decisions are aligned with the
underlying hyperbolic geometry.

Taken together, the above lines of work expose several complementary degrees
of freedom in hop-by-hop routing, but they have largely been studied
separately. Information-theoretic routing studies have shown that the
forwarding representation can be made substantially more regular by an
appropriate node ordering, typically assuming that the underlying routing
system is already fixed. Equal-cost routing, in turn, explicitly exposes
shortest-path multiplicity, but primarily uses it for load distribution,
resilience, or traffic engineering. Hyperbolic greedy navigation exploits
geometric information directly and can produce highly ordered forwarding
patterns, but does not preserve an exact shortest-path guarantee. The present
work connects these perspectives by treating local shortest-path multiplicity
as a deterministic routing design space and using hyperbolic geometry to
select, among shortest-path-compatible next hops, those decisions that most
closely conform to greedy navigation. Combined with angular node ordering,
this allows us to study how much forwarding regularity can be recovered
without sacrificing exact hop-count shortest paths, and how the available
gain depends on the structural amount of shortest-path freedom in the
network.

% ================================================================
\section{Shortest-Path Multiplicity as a Routing Design Space}
\label{sec:sp-multiplicity}
% ================================================================

Shortest-path multiplicity creates routing freedom, but the amount of
exploitable freedom depends on the forwarding architecture. From a purely
graph-theoretic perspective, every shortest path between a source and a
destination is an admissible alternative. Recent work has shown that such
end-to-end shortest-path multiplicity can be substantial in complex networks
and may arise naturally from local network evolution
\cite{vazquez2026}. However, not every arbitrary collection of shortest paths
can be implemented by deterministic destination-based hop-by-hop forwarding.
In this section, we distinguish these levels of routing freedom and show that
the multi-valued FIB representation provides an exact parametrization of the
complete hop-by-hop shortest-path design space.

Let $G=(V,E)$ be a connected, undirected, unweighted graph with
$|V|=N$, and let $d_G(u,t)$ denote the shortest-path distance between
nodes $u$ and $t$. For two distinct nodes $s,t\in V$, let
$\mathcal{P}_{st}$ denote the set of all shortest paths from $s$ to $t$,
and let

\begin{equation}
\sigma_{st}=|\mathcal{P}_{st}|
\label{eq:sigma}
\end{equation}

denote their end-to-end shortest-path multiplicity.

% ----------------------------------------------------------------
\subsection{Source-Routed Shortest-Path Systems}
\label{subsec:source-sp}
% ----------------------------------------------------------------

The largest possible routing freedom is obtained if one complete shortest path
can be selected independently for every source--destination pair. We refer to
such a collection as a \emph{source-routed shortest-path system}.

For every ordered pair $(s,t)$, $s\neq t$, select

\begin{equation}
P_{st}\in\mathcal{P}_{st}.
\label{eq:source-choice}
\end{equation}

No consistency is required between the paths selected for different
source--destination pairs. For example, a path from $s$ to $t$ may traverse
a node $u$ and continue through neighbor $v$, while the independently selected
path from $u$ to the same destination $t$ may leave $u$ through another
neighbor. Such a path family can still be realized if the forwarding state
associated with the packet or flow identifies the complete route to be
followed.

Let $\mathcal{R}_{\mathrm{SRC}}$ denote the set of all source-routed
shortest-path systems. Since the choices in \eqref{eq:source-choice} are
independent,

\begin{equation}
|\mathcal{R}_{\mathrm{SRC}}|
=
\prod_{\substack{s,t\in V\\s\neq t}}
\sigma_{st}.
\label{eq:source-space}
\end{equation}

Thus, end-to-end shortest-path multiplicity directly measures the available
choice at the source-routing level.

% ----------------------------------------------------------------
\subsection{Hop-by-Hop Realizability and Suffix Consistency}
\label{subsec:suffix-consistency}
% ----------------------------------------------------------------

Destination-based hop-by-hop routing imposes a stronger consistency
requirement. At a node $u$, the forwarding decision toward destination $t$
depends only on the current node and the destination, not on the source from
which the packet originated. Consequently, whenever two selected routes toward
$t$ reach the same intermediate node, their remaining parts must coincide.

For a path
$P=(v_0,v_1,\ldots,v_\ell)$ containing node $u=v_i$, let
$\operatorname{suffix}_u(P)=(v_i,v_{i+1},\ldots,v_\ell)$ denote the suffix of
$P$ starting at $u$. We also define $P_{tt}=(t)$.

\paragraph{Definition 1 (Suffix consistency).}
A shortest-path family $\{P_{st}\}$ is called \emph{suffix-consistent} if,
for every selected path $P_{st}$ and every node $u$ occurring on that path,

\begin{equation}
\operatorname{suffix}_u(P_{st})=P_{ut}.
\label{eq:suffix}
\end{equation}

Suffix consistency exactly characterizes deterministic destination-based
hop-by-hop realizability.

\paragraph{Proposition 1 (Hop-by-hop realizability).}
A family of selected shortest paths can be implemented by a deterministic
destination-based hop-by-hop forwarding function if and only if it is
suffix-consistent.

\emph{Proof.}
Assume first that the path family is generated by a destination-based
forwarding function $f(u,t)$. Whenever a packet is at node $u$ with destination
$t$, the same next hop $f(u,t)$ is selected independently of the packet's
source. Repeating this argument at every subsequent node uniquely determines
the remaining route from $u$ to $t$. Hence, every route passing through $u$
must have the same suffix $P_{ut}$, and the family is suffix-consistent.

Conversely, assume that the selected path family is suffix-consistent.
For every $u\neq t$, define $f(u,t)$ as the first hop of $P_{ut}$.
Equation~\eqref{eq:suffix} guarantees that the same forwarding decision is
consistent with every selected route toward $t$ that passes through $u$.
Therefore, the entire path family is realizable by destination-based
hop-by-hop forwarding.
\hfill$\square$

Let $\mathcal{R}_{\mathrm{HBH}}$ denote the set of shortest-path systems
realizable in this way. Proposition~1 implies that

\begin{equation}
\mathcal{R}_{\mathrm{HBH}}
=
\left\{
\mathcal{S}\in\mathcal{R}_{\mathrm{SRC}}:
\mathcal{S}\ \text{is suffix-consistent}
\right\}.
\label{eq:hbh-suffix}
\end{equation}

Hence, hop-by-hop forwarding does not have access to the entire end-to-end
shortest-path design space.

% ----------------------------------------------------------------
\subsection{Multi-Valued FIBs and Local Shortest-Path Multiplicity}
\label{subsec:multivalued-fib}
% ----------------------------------------------------------------

The forwarding freedom that remains under the hop-by-hop constraint can be
described locally. For node $u$ and destination $t$, define the set of
\emph{shortest-path-compatible next hops}

\begin{equation}
\mathcal{H}(u,t)
=
\left\{
w\in N_G(u):
d_G(w,t)=d_G(u,t)-1
\right\},
\label{eq:admissible-nh}
\end{equation}

where $N_G(u)$ denotes the neighbors of $u$. Since $G$ is connected,
$\mathcal{H}(u,t)$ is nonempty whenever $u\neq t$.

We call

\begin{equation}
m(u,t)=|\mathcal{H}(u,t)|
\label{eq:local-multiplicity}
\end{equation}

the \emph{local shortest-path next-hop multiplicity}. The collection of all
sets $\mathcal{H}(u,t)$ constitutes a \emph{multi-valued FIB}: instead of
storing one next hop for each destination, it exposes all next hops that
preserve shortest-path forwarding.

The local multiplicity $m(u,t)$ and the end-to-end multiplicity
$\sigma_{ut}$ are related but are not identical. Every shortest path from
$u$ to $t$ begins with exactly one element of $\mathcal{H}(u,t)$. Partitioning
the set of shortest paths according to their first hop gives

\begin{equation}
\sigma_{ut}
=
\sum_{w\in\mathcal{H}(u,t)}
\sigma_{wt},
\qquad
\sigma_{tt}=1.
\label{eq:sigma-recursion}
\end{equation}

Consequently,

\begin{equation}
m(u,t)\leq\sigma_{ut}.
\label{eq:m-le-sigma}
\end{equation}

The inequality can be strict by an arbitrarily large factor: many distinct
shortest paths may share the same first hop and branch only farther downstream.
Thus, $\sigma_{ut}$ measures end-to-end path diversity, whereas $m(u,t)$
measures the routing freedom that is immediately exploitable by the FIB entry
at node $u$.

% ----------------------------------------------------------------
\subsection{The Complete Hop-by-Hop Shortest-Path Design Space}
\label{subsec:direct-hbh}
% ----------------------------------------------------------------

A deterministic \emph{direct shortest-path selector} chooses exactly one
element from every admissible next-hop set:

\begin{equation}
f(u,t)\in\mathcal{H}(u,t),
\qquad u\neq t,
\label{eq:direct-selector}
\end{equation}

with $f(t,t)=t$. Importantly, these local choices may be made independently.

\paragraph{Proposition 2 (Shortest-path guarantee).}
Every selector satisfying \eqref{eq:direct-selector} generates a loop-free,
suffix-consistent hop-by-hop routing system whose route from $u$ to $t$ has
exactly $d_G(u,t)$ hops.

\emph{Proof.}
By definition of $\mathcal{H}(u,t)$,

\begin{equation}
d_G(f(u,t),t)=d_G(u,t)-1.
\end{equation}

Hence, along the forwarding sequence toward $t$, the graph distance to the
destination decreases by exactly one at every hop. It can therefore never
increase or repeat, which excludes routing loops. Starting at $u$, the distance
reaches zero after exactly $d_G(u,t)$ forwarding steps, so the resulting path
is a shortest path. Since $f(u,t)$ is uniquely defined for each node and
destination, every packet reaching the same node $u$ with destination $t$
continues along the same suffix. Thus, suffix consistency follows
automatically.
\hfill$\square$

For a fixed destination $t$, it is useful to consider the directed graph

\begin{equation}
D_t=(V,A_t),
\qquad
A_t=
\left\{
(u,w):w\in\mathcal{H}(u,t)
\right\}.
\label{eq:sp-dag}
\end{equation}

Every arc in $D_t$ decreases the distance to $t$ by one; therefore, $D_t$ is
a directed acyclic graph layered by graph distance from $t$. Selecting one
outgoing arc from every $u\neq t$ according to
\eqref{eq:direct-selector} produces a destination-rooted shortest-path tree.
Conversely, every shortest-path tree rooted at $t$ defines exactly one such
next-hop selection for that destination.

Thus, a deterministic hop-by-hop shortest-path routing system can equivalently
be viewed as a collection of one destination-rooted shortest-path tree for
each destination.

More strongly, the direct multi-valued-FIB construction parametrizes the
\emph{entire} deterministic hop-by-hop shortest-path design space.

\paragraph{Proposition 3 (Completeness of direct selection).}
There is a one-to-one correspondence between admissible direct selectors
satisfying \eqref{eq:direct-selector} and deterministic destination-based
hop-by-hop shortest-path systems. Therefore,

\begin{equation}
\mathcal{R}_{\mathrm{DIRECT}}
=
\mathcal{R}_{\mathrm{HBH}}.
\label{eq:direct-equals-hbh}
\end{equation}

\emph{Proof.}
Proposition~2 shows that every admissible selector generates an element of
$\mathcal{R}_{\mathrm{HBH}}$. Conversely, any hop-by-hop shortest-path system
has a unique next hop $f(u,t)$ for every node--destination pair. Because its
route is a shortest path, that next hop necessarily satisfies
$f(u,t)\in\mathcal{H}(u,t)$. Hence, every element of
$\mathcal{R}_{\mathrm{HBH}}$ is represented by an admissible direct selector.
The correspondence is unique because two selectors differing at some pair
$(u,t)$ induce different first hops for the route from $u$ to $t$.
\hfill$\square$

An immediate consequence is that the number of hop-by-hop shortest-path
systems is

\begin{equation}
|\mathcal{R}_{\mathrm{HBH}}|
=
\prod_{\substack{u,t\in V\\u\neq t}}
m(u,t).
\label{eq:hbh-space-size}
\end{equation}

Equivalently, for a single destination $t$, the number of admissible
destination-rooted shortest-path trees is

\begin{equation}
\prod_{u\neq t}m(u,t).
\label{eq:spt-count}
\end{equation}

Comparing \eqref{eq:source-space} and \eqref{eq:hbh-space-size} makes the
architectural restriction explicit: source routing can independently exploit
complete end-to-end shortest paths, while hop-by-hop routing can independently
exploit only locally admissible next hops.

% ----------------------------------------------------------------
\subsection{Ordering-Induced Shortest-Path Systems}
\label{subsec:ordering-induced}
% ----------------------------------------------------------------

A common way to resolve shortest-path multiplicity is to impose a single
global ordering on the nodes and use it as a deterministic tie-breaking rule.
Let

\begin{equation}
\pi:V\rightarrow\{1,\ldots,N\}
\end{equation}

be a bijective node ranking. For definiteness, we define the
ordering-induced selector as

\begin{equation}
f_{\pi}(u,t)
=
\arg\min_{w\in\mathcal{H}(u,t)}
\pi(w).
\label{eq:ordering-selector}
\end{equation}

Using the opposite ranking convention would only reverse the corresponding
precedence relations. The essential restriction is that the same single
global ordering $\pi$ must resolve every local shortest-path choice.

Let

\begin{equation}
\mathcal{R}_{\mathrm{ORD}}
=
\left\{
f_{\pi}:\pi\ \text{is a permutation of }V
\right\}
\end{equation}

denote the set of routing systems obtainable in this manner. Clearly,

\begin{equation}
\mathcal{R}_{\mathrm{ORD}}
\subseteq
\mathcal{R}_{\mathrm{HBH}}.
\label{eq:ord-subset}
\end{equation}

However, a direct hop-by-hop selection need not be representable by any single
global ordering.

To characterize this restriction, consider an arbitrary direct selector $f$.
For each local choice $f(u,t)$ and every non-selected alternative

\begin{equation}
h\in
\mathcal{H}(u,t)\setminus\{f(u,t)\},
\end{equation}

an ordering that reproduces $f$ through \eqref{eq:ordering-selector} must
satisfy

\begin{equation}
\pi(f(u,t))<\pi(h).
\label{eq:precedence}
\end{equation}

These constraints define the directed \emph{ordering-constraint graph}

\begin{equation}
C_f=(V,E_f),
\end{equation}

where

\begin{equation}
E_f=
\left\{
(f(u,t),h):
h\in\mathcal{H}(u,t)\setminus\{f(u,t)\}
\right\}.
\label{eq:constraint-graph}
\end{equation}

An arc $(a,b)$ means that $a$ must precede $b$ in the global node ordering.

\paragraph{Proposition 4 (Ordering realizability).}
A direct hop-by-hop shortest-path system $f$ can be generated by a single
global node ordering according to \eqref{eq:ordering-selector} if and only if
the constraint graph $C_f$ is acyclic.

\emph{Proof.}
If $f$ is generated by a global ordering $\pi$, every arc $(a,b)\in E_f$
satisfies $\pi(a)<\pi(b)$. A directed cycle would therefore imply a strict
ordering of the form
$\pi(v_1)<\pi(v_2)<\cdots<\pi(v_k)<\pi(v_1)$, which is impossible.
Hence, $C_f$ must be acyclic.

Conversely, if $C_f$ is acyclic, it admits a topological ordering. Assigning
node ranks according to any such ordering satisfies every constraint in
\eqref{eq:precedence}; therefore, $f(u,t)$ is ranked before every alternative
in $\mathcal{H}(u,t)$ for every pair $(u,t)$, and
\eqref{eq:ordering-selector} reproduces $f$.
\hfill$\square$

This characterization illustrates why global ordering can access only a
restricted part of the hop-by-hop design space. For example, suppose that two
different node--destination pairs both admit next hops $a$ and $b$. Selecting
$a$ in the first case imposes $a\prec b$, while selecting $b$ in the second
imposes $b\prec a$. The resulting two-cycle in $C_f$ makes the direct selection
impossible to reproduce with a single global ordering, although it remains a
perfectly valid hop-by-hop shortest-path system.

% ----------------------------------------------------------------
\subsection{Hierarchy of Shortest-Path Routing Freedom}
\label{subsec:sp-hierarchy}
% ----------------------------------------------------------------

The preceding results establish the following hierarchy:

\begin{equation}
\boxed{
\mathcal{R}_{\mathrm{ORD}}
\subseteq
\mathcal{R}_{\mathrm{HBH}}
=
\mathcal{R}_{\mathrm{DIRECT}}
\subseteq
\mathcal{R}_{\mathrm{SRC}}
}
\label{eq:routing-hierarchy}
\end{equation}

where the last inclusion identifies each hop-by-hop forwarding system with the
source--destination path family it induces.

The inclusions need not be strict for every graph. In a tree, for example,
every node pair has a unique shortest path, so

\begin{equation}
\sigma_{st}=m(s,t)=1
\end{equation}

and all three design spaces collapse to a single routing system. In networks
with abundant shortest-path multiplicity, however, source routing, direct
hop-by-hop selection, and global-ordering-induced selection may provide
substantially different degrees of freedom.

For the experimental analysis, we characterize the locally exploitable
multiplicity by the network-wide mean

\begin{equation}
\overline{m}
=
\frac{1}{N(N-1)}
\sum_{\substack{u,t\in V\\u\neq t}}
m(u,t),
\label{eq:mean-local-multiplicity}
\end{equation}

and by the fraction of node--destination pairs that offer a genuine local
choice,

\begin{equation}
P_{\mathrm{multi}}
=
\frac{
\left|
\left\{
(u,t):
u\neq t,\;
m(u,t)>1
\right\}
\right|
}{
N(N-1)
}.
\label{eq:pmulti}
\end{equation}

These quantities complement the conventional end-to-end shortest-path
multiplicity $\sigma_{st}$ by measuring how much of the structural path
diversity is directly available to destination-based forwarding. The central
question of the remainder of this paper is how effectively this hop-by-hop
design freedom can be exploited to produce more orderly forwarding patterns.
The next section introduces a geometry-aware selector that uses hyperbolic
distance to resolve the alternatives in $\mathcal{H}(u,t)$ while remaining
entirely within $\mathcal{R}_{\mathrm{HBH}}$.

% ================================================================
\section{Greedy-Conform Shortest-Path Selection}
\label{sec:gcsp}
% ================================================================

The previous section established that the multi-valued FIB exposes the complete
design space of deterministic destination-based hop-by-hop shortest-path
routing. We now introduce a particular selector within this space that uses
geometric information to resolve local shortest-path multiplicity.

Our motivation comes from the strong regularity previously observed for greedy
navigation in hyperbolically embedded complex networks. Greedy routing is
entirely destination-aware: at every node it selects the neighbor that is
geometrically closest to the destination. This geometric preference tends to
produce highly ordered forwarding patterns when node identifiers are arranged
according to their hyperbolic angular coordinates. However, unrestricted greedy
routing does not generally guarantee hop-count shortest paths. We therefore
retain its geometric preference while constraining every forwarding decision
to remain inside the hop-by-hop shortest-path design space.

% ----------------------------------------------------------------
\subsection{Geometry-Aware Resolution of Shortest-Path Multiplicity}
\label{subsec:gcsp-definition}
% ----------------------------------------------------------------

Assume that every node $u\in V$ is associated with coordinates in a hyperbolic
metric space, and let $d_H(u,t)$ denote the hyperbolic distance between nodes
$u$ and $t$.

Ordinary greedy forwarding toward destination $t$ selects

\begin{equation}
g(u,t)
=
\arg\min_{w\in N_G(u)}
d_H(w,t),
\label{eq:greedy-selector}
\end{equation}

where the minimization is taken over all neighbors of $u$. The choice depends
only on the embedding and the destination and does not explicitly account for
graph-theoretic shortest-path distance.

In contrast, the admissible next-hop set introduced in
Section~\ref{sec:sp-multiplicity},

\begin{equation}
\mathcal{H}(u,t)
=
\left\{
w\in N_G(u):
d_G(w,t)=d_G(u,t)-1
\right\},
\end{equation}

contains exactly those neighbors that preserve hop-count shortest-path
forwarding.

We define the \emph{greedy-conform shortest-path} (GCSP) selector as

\begin{equation}
f_{\mathrm{GCSP}}(u,t)
=
\arg\min_{w\in\mathcal{H}(u,t)}
d_H(w,t).
\label{eq:gcsp-selector}
\end{equation}

Thus, GCSP first enforces the graph-theoretic shortest-path constraint and
uses hyperbolic distance only to resolve the remaining multiplicity.

Equivalently, GCSP can be interpreted as

\begin{quote}
greedy geometric preference subject to a strict shortest-path constraint.
\end{quote}

Another useful interpretation is that GCSP projects the unrestricted greedy
choice onto the shortest-path DAG associated with the destination.

% ----------------------------------------------------------------
\subsection{Shortest-Path Guarantee}
\label{subsec:gcsp-shortest}
% ----------------------------------------------------------------

Since

\begin{equation}
f_{\mathrm{GCSP}}(u,t)\in\mathcal{H}(u,t)
\end{equation}

for every $u\neq t$, the general results of
Section~\ref{sec:sp-multiplicity} immediately apply.

\paragraph{Corollary 1.}
GCSP defines a deterministic, loop-free, destination-based hop-by-hop routing
system, and every route produced by GCSP is a hop-count shortest path.

Indeed,

\begin{equation}
d_G(f_{\mathrm{GCSP}}(u,t),t)
=
d_G(u,t)-1
\end{equation}

at every forwarding step. Hence the remaining shortest-path distance decreases
monotonically by exactly one until the destination is reached.

The role of hyperbolic geometry is therefore restricted to selecting
\emph{which} shortest path is followed; it never changes the length of the
resulting route.

% ----------------------------------------------------------------
\subsection{Relationship to Unrestricted Greedy Routing}
\label{subsec:gcsp-vs-greedy}
% ----------------------------------------------------------------

Because

\begin{equation}
\mathcal{H}(u,t)\subseteq N_G(u),
\end{equation}

the GCSP minimization is performed over a subset of the candidate set used by
ordinary greedy routing. Consequently, the two forwarding rules coincide
whenever the unrestricted greedy next hop is also shortest-path compatible.

Assuming unique geometric minima, if

\begin{equation}
g(u,t)\in\mathcal{H}(u,t),
\label{eq:greedy-admissible}
\end{equation}

then

\begin{equation}
f_{\mathrm{GCSP}}(u,t)=g(u,t).
\label{eq:gcsp-equals-greedy}
\end{equation}

GCSP therefore differs from greedy routing only at node--destination pairs where the geometrically preferred neighbor would violate the shortest-path constraint.

This suggests a useful measure of geometric compatibility between greedy and
shortest-path forwarding,

\begin{equation}
P_{\mathrm{GSP}}
=
\frac{
\left|
\left\{
(u,t):
u\neq t,\;
g(u,t)\in\mathcal{H}(u,t)
\right\}
\right|
}{
N(N-1)
},
\label{eq:greedy-sp-compatibility}
\end{equation}

which gives the fraction of node--destination pairs at which unrestricted
greedy forwarding already selects a shortest-path-compatible next hop.

A large value of $P_{\mathrm{GSP}}$ implies that GCSP inherits a substantial
fraction of the local forwarding decisions of greedy navigation while
eliminating those greedy decisions that would increase hop count.

% ----------------------------------------------------------------
\subsection{Destination-Dependent Selection Versus Global Ordering}
\label{subsec:gcsp-vs-ordering}
% ----------------------------------------------------------------

GCSP differs fundamentally from ordering-induced shortest-path selection.
Under a global node ordering $\pi$, the shortest-path next hop is selected as

\begin{equation}
f_{\pi}(u,t)
=
\arg\min_{w\in\mathcal{H}(u,t)}
\pi(w).
\end{equation}

The relative preference between two candidate next hops $a$ and $b$ is
therefore global: if $\pi(a)<\pi(b)$, then $a$ is preferred to $b$ in every
multi-valued FIB entry in which they appear together.

GCSP has no such restriction. Its comparison

\begin{equation}
d_H(a,t)
\lessgtr
d_H(b,t)
\end{equation}

depends explicitly on the destination. It is therefore possible that

\begin{equation}
d_H(a,t_1)<d_H(b,t_1)
\end{equation}

for one destination, while

\begin{equation}
d_H(b,t_2)<d_H(a,t_2)
\end{equation}

for another. GCSP can realize both preferences simultaneously, whereas a
single global ordering cannot.

This destination dependence is precisely the additional flexibility exposed
by direct shortest-path selection. GCSP uses this flexibility in a structured,
geometry-driven manner rather than choosing independently at random.

% ----------------------------------------------------------------
\subsection{Equivariance Under Node Relabeling}
\label{subsec:gcsp-relabeling}
% ----------------------------------------------------------------

A further distinction between GCSP and ordering-induced routing concerns node identifiers. GCSP is defined entirely through graph adjacency, graph distance, and hyperbolic distance; node identifiers themselves play no role.

Let $\rho$ be an arbitrary permutation of the node labels, and suppose that
the adjacency matrix and hyperbolic coordinates are relabeled consistently.
Denote quantities in the relabeled representation by a prime. Then

\begin{equation}
\mathcal{H}'(\rho(u),\rho(t))
=
\left\{
\rho(w):w\in\mathcal{H}(u,t)
\right\},
\end{equation}

and hyperbolic distances are preserved,

\begin{equation}
d'_H(\rho(w),\rho(t))=d_H(w,t).
\end{equation}

Consequently,

\begin{equation}
f'_{\mathrm{GCSP}}(\rho(u),\rho(t))
=
\rho\!\left(f_{\mathrm{GCSP}}(u,t)\right).
\label{eq:gcsp-equivariance}
\end{equation}

Thus, a consistent relabeling changes only the representation of the GCSP
routing system, not its physical forwarding decisions.

This property has an important consequence for forwarding entropy. For a fixed
physical node, relabeling does not change how many destinations are assigned
to each physical next hop. Hence, zero-order forwarding entropy $H_0$, which
depends only on next-hop frequencies, is invariant under such a relabeling.

First-order entropy $H_1$, in contrast, also depends on the sequential
arrangement of destinations in the FIB. Reordering destination identifiers may
place destinations mapped to the same next hop into contiguous regions and can
therefore change $H_1$ substantially even though the underlying physical
routing system remains unchanged.

This separation allows us to distinguish two effects experimentally:

\begin{enumerate}
    \item the routing rule determines the partition of destinations among
    physical next hops, reflected in $H_0$; and
    \item the node ordering determines how these destination classes are
    arranged along the forwarding string, strongly affecting $H_1$.
\end{enumerate}

For geometry-based forwarding in hyperbolic networks, angular ordering is
expected to be particularly effective in the second role because destinations
that are geometrically similar become adjacent in identifier space.

% ----------------------------------------------------------------
\subsection{Geometric Tie Breaking}
\label{subsec:gcsp-ties}
% ----------------------------------------------------------------

Equation~\eqref{eq:gcsp-selector} assumes a unique minimum hyperbolic distance.
Exact geometric ties are unlikely for continuously distributed coordinates,
but a complete deterministic specification requires a secondary rule. We
therefore define GCSP operationally as lexicographic minimization of

\begin{equation}
\left(d_H(w,t),\,\tau(w)\right),
\label{eq:gcsp-tiebreak}
\end{equation}

where $\tau$ is a fixed deterministic tie-breaking ranking used only when
hyperbolic distances are equal.

The secondary ranking does not affect the shortest-path guarantee because all
candidates already belong to $\mathcal{H}(u,t)$. In the numerical experiments
reported below, geometric ties were not observed to play a material role.

% ----------------------------------------------------------------
\subsection{Role of GCSP in the Routing-Space Hierarchy}
\label{subsec:gcsp-hierarchy}
% ----------------------------------------------------------------

GCSP is a particular element of the complete hop-by-hop shortest-path design
space,

\begin{equation}
f_{\mathrm{GCSP}}
\in
\mathcal{R}_{\mathrm{HBH}}
=
\mathcal{R}_{\mathrm{DIRECT}}.
\end{equation}

Unlike arbitrary direct selection, however, GCSP is generated by a simple
local geometric principle. Unlike ordering-induced routing, it is
destination-dependent and is not restricted by a single global ranking.
Unlike unrestricted greedy routing, it never leaves the shortest-path design
space.

The construction therefore occupies an intermediate position:

\begin{equation}
\boxed{
\text{greedy geometric preference}
+
\text{shortest-path admissibility}
\;\longrightarrow\;
\text{GCSP}.
}
\end{equation}

The central experimental question is whether this combination can preserve
the low-entropy structural organization associated with greedy navigation
while retaining the routing guarantees and forwarding architecture of
destination-based shortest-path routing.

% ================================================================
\section{Experimental Methodology}
\label{sec:methods}
% ================================================================

% \subsection{Network Ensembles}
% \label{sec:network-ensembles}
\subsection{Synthetic Network Ensembles}
\label{subsec:synthetic-networks}

We evaluate the proposed shortest-path selection mechanisms on ensembles of
synthetic hyperbolic complex networks. All networks are undirected and
unweighted and contain $N=1000$ nodes. Node coordinates are sampled in a
hyperbolic disk according to the standard radial--angular construction. Each
node $u$ is assigned polar coordinates $(r_u,\theta_u)$, where the radial
coordinate reflects its hierarchical position and the angular coordinate
represents similarity. The parameter $\alpha$ controls the radial
concentration of nodes: smaller values of $\alpha$ place a larger fraction of
nodes closer to the center of the disk, producing a more pronounced
hub-dominated core, whereas larger values move more nodes toward the
periphery and result in a less heterogeneous topology.

For a given realization, the initial edge set is constructed using the
deterministic hyperbolic distance threshold
\begin{equation}
    E_R =
    \left\{
        \{u,v\} :
        d_H(u,v) < R
    \right\},
\end{equation}
where $d_H(u,v)$ denotes the hyperbolic distance between nodes $u$ and $v$.
Thus, for fixed $\alpha$ and $N$, the threshold parameter $R$ primarily
controls network density: decreasing $R$ produces denser networks, whereas
increasing $R$ yields progressively sparser topologies.

To guarantee connectedness in all realizations, we augment the
distance-threshold graph with the inward-link rule introduced and analyzed
in~\cite{vida2022connected}. For every node $u$ except the node with minimum
radial coordinate, let
\begin{equation}
    \mathcal{I}(u)
    =
    \{v\in V : r_v < r_u\}
\end{equation}
denote the set of nodes located radially closer to the center. If $u$ has no
edge in $E_R$ toward any node in $\mathcal{I}(u)$, we add an edge to its
hyperbolically closest inward node,
\begin{equation}
    v^\star(u)
    =
    \arg\min_{v\in\mathcal{I}(u)}
    d_H(u,v).
\end{equation}
Equivalently, the resulting graph can be viewed as the union of the
distance-threshold graph and the nearest-inward hyperbolic spanning-tree
structure. Because the radial coordinate decreases strictly along every
inward link, repeated traversal of such links eventually reaches the
innermost node; consequently, the augmented graph is connected.

The effect of this augmentation was studied in detail in
\cite{vida2022connected}. Analytical estimates and extensive numerical
experiments showed that the number of additional links required for
connectedness can be predicted from the model parameters and, over a broad
range of practically relevant settings, remains small compared with the
original edge set. Moreover, the augmentation was found to have only a
limited effect on macroscopic network characteristics such as the average
degree and the degree distribution. In the parameter regimes considered in
the present experiments, the number of added inward links is likewise
negligible relative to the total number of edges. We therefore use this rule
solely as a connectivity safeguard, while all subsequent shortest-path
computations and routing comparisons are performed on the resulting connected
graphs without any further modification.

We consider two complementary families of ensembles. The first is a
\emph{density sweep}, designed to investigate how the amount of
shortest-path freedom changes as the network becomes progressively denser.
Here we fix
\begin{equation}
    \alpha = 1
\end{equation}
and generate ensembles for
\begin{equation}
    R \in \{9,10,11,12\}.
\end{equation}
Each ensemble contains 20 independently generated realizations. These four
settings span markedly different density regimes while preserving the same
network size and radial-distribution parameter. In particular, the $R=12$
ensemble has mean degree approximately $6.37$, whereas decreasing $R$
produces successively denser networks. This sweep allows us to examine
whether increasing edge redundancy creates additional locally exploitable
shortest-path alternatives and, in turn, greater freedom for entropy-aware
shortest-path selection.

The second family is a \emph{degree-heterogeneity sweep}. Its purpose is to
separate the effect of network heterogeneity from the simpler effect of
average degree. We therefore vary
\begin{equation}
    \alpha \in \{0.6,0.7,0.8,0.9,1.0\}
\end{equation}
while adjusting $R$ separately for each value of $\alpha$ so that the mean
degree remains close to
\begin{equation}
    \langle k\rangle \simeq 10.
\end{equation}
Again, each ensemble consists of 20 independent realizations. The realized
ensemble-average degrees for
$\alpha=0.6,0.7,0.8,0.9,1.0$ are
\begin{equation}
    9.70,\quad
    10.39,\quad
    10.12,\quad
    10.03,\quad
    10.19,
\end{equation}
respectively. The $\alpha=1$ ensemble in this sweep is identical to the
$R=11$ ensemble of the density sweep and therefore provides a common
reference point between the two experiments.

Although the mean degree is approximately fixed in the second sweep, the
degree distribution changes substantially with $\alpha$. To quantify this
variation, we use the coefficient of variation
\begin{equation}
    CV_k =
    \frac{\sigma_k}{\langle k\rangle},
\end{equation}
together with the normalized second moment
\begin{equation}
    \frac{\langle k^2\rangle}
         {\langle k\rangle^2}
\end{equation}
and the maximum degree $k_{\max}$. The ensemble-average values of $CV_k$
decrease from approximately $2.54$ at $\alpha=0.6$ to $1.26$ at
$\alpha=1.0$, confirming that the second experiment changes degree
heterogeneity substantially while keeping network density nearly constant.
This controlled sweep therefore allows us to distinguish the effect of
structural heterogeneity and core organization from that of edge density
alone.

Together, the two ensemble families provide complementary views of
shortest-path multiplicity. The density sweep changes the overall amount of
topological redundancy, whereas the $\alpha$ sweep changes how a comparable
number of links is distributed across the network. This distinction is
central to our experimental analysis, since it allows us to test whether the
freedom available to shortest-path selection is determined merely by the
number of links or also by the structural organization of those links.
% TODO:
% - Hyperbolic random graph generation model.
% - N values.
% - R / average-degree regimes.
% - Number of independent realizations per setting.
% - Connectivity condition / connected realization generation.

\subsection{Internet AS Topology}
\label{sec:network-data}

For real-network validation, we use the hyperbolically embedded Internet AS
topology released with the Internet mapping study of Boguñá
et al.~\cite{boguna2010sustaining}. The data correspond to a June 2009
Internet snapshot and contain 23,752 AS nodes and 58,416 AS links together
with their inferred hyperbolic coordinates. From this network we select the
1,000 nodes with the smallest radial coordinates and use the subgraph induced
by these nodes. We refer to this induced subgraph as \emph{AS1000}.

\begin{figure}[t]
    \centering
    \includegraphics[width=0.68\linewidth]{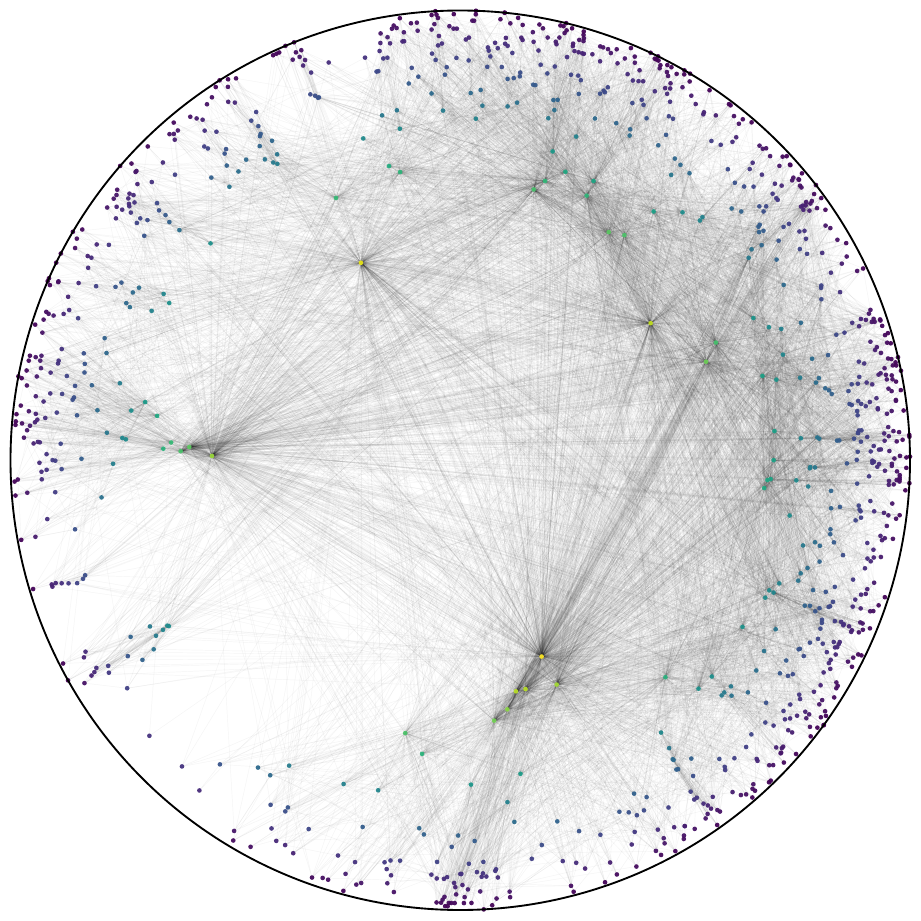}
    \caption{
    Visualization of the AS1000 induced subgraph. The nodes correspond to the
    1,000 smallest-radial-coordinate AS nodes of the hyperbolically embedded
    Internet topology of Boguñá et al.~\cite{boguna2010sustaining}, and edges
    represent the links of the induced subgraph. The angular positions are
    given by the inferred hyperbolic angular coordinates, while the displayed
    radial positions are proportional to the hyperbolic radial coordinates,
    scaled so that the outer circle corresponds to the largest radial
    coordinate within AS1000.
    }
    \label{fig:as1000-topology}
\end{figure}

The same shortest-path selection, node-ordering, and entropy-analysis pipeline
is then applied to AS1000 as to the synthetic networks. Figure~\ref{fig:as1000-topology}
illustrates the resulting induced subgraph.

\subsection{Node Orderings}
\label{sec:node-orderings}

The forwarding entropy of a hop-by-hop routing system depends not only on
which physical next hop is selected for each destination, but also on the
ordering of destination identifiers in the corresponding FIB string. We
therefore evaluate every routing construction under two different node
orderings.

The first is a \emph{random ordering}. For each network realization, we
generate a uniformly random permutation of the $N$ node identifiers. This
provides a geometry-agnostic baseline in which consecutive destinations in
the FIB have no systematic relation to their positions in the hyperbolic
embedding.

The second is \emph{hyperbolic angular ordering}. If node $u$ has angular
coordinate $\theta_u$, the nodes are assigned identifiers according to
increasing angular coordinate,
\begin{equation}
    \theta_{\pi^{-1}(1)}
    \leq
    \theta_{\pi^{-1}(2)}
    \leq
    \cdots
    \leq
    \theta_{\pi^{-1}(N)} .
\end{equation}
Thus, nodes that are close in the similarity dimension of the hyperbolic
embedding tend to occupy nearby positions in the identifier space. Previous
work showed that this ordering can substantially increase the sequential
regularity of forwarding strings in hyperbolic complex networks, motivating
its use here as the geometry-informed ordering baseline.

For routing rules whose physical forwarding decisions are independent of
node identifiers, such as GCSP and a previously sampled random direct
shortest-path system, the two orderings correspond to consistent relabelings
of the same physical routing system. Both destination positions and next-hop
identifiers are permuted consistently. Consequently, the frequency with which
a physical next hop is used is unchanged, and therefore the zero-order
forwarding entropy $H_0$ is invariant under the change of ordering. The
first-order entropy $H_1$, however, depends on the sequential arrangement of
next-hop symbols and can change substantially when destinations assigned to
the same or related next hops become contiguous in the FIB.

This distinction is particularly important for angular ordering: any
reduction in $H_1$ obtained by consistently relabeling an otherwise fixed
routing system reflects increased sequential organization rather than a change
in next-hop frequencies. In contrast, the ordering-induced shortest-path
selector considered in the next subsection uses the node ordering itself to
resolve shortest-path multiplicity. In that case, changing the ordering may
also change the underlying physical shortest-path system.
% Optional later:
% \item hierarchical-clustering/post-order ordering as an embedding-free baseline.

\subsection{Shortest-Path Selection Strategies}
\label{sec:sp-selection-strategies}

For each network realization and each node--destination pair $(u,t)$,
$u\neq t$, we first construct the complete set of shortest-path-compatible
next hops
\begin{equation}
    \mathcal{H}(u,t)
    =
    \left\{
        w\in N_G(u):
        d_G(w,t)=d_G(u,t)-1
    \right\}.
\end{equation}
As established in Section~3, selecting exactly one element of
$\mathcal{H}(u,t)$ for every pair $(u,t)$ completely specifies a
deterministic destination-based hop-by-hop shortest-path routing system.
We compare three different mechanisms for resolving this local
shortest-path multiplicity.

\begin{enumerate}

    \item \textbf{Random direct SP.}
    For every $(u,t)$, one admissible next hop is selected uniformly at
    random,
    \begin{equation}
        f_{\mathrm{rnd}}(u,t)
        \sim
        \mathrm{Uniform}\bigl(\mathcal{H}(u,t)\bigr).
    \end{equation}
    This provides an unstructured baseline that exploits the complete direct
    hop-by-hop shortest-path design space without using either geometric
    information or a global node ranking. For each network realization, the
    random direct routing system is sampled once in the original labeling and
    then consistently relabeled under the random and angular node orderings.
    Consequently, the two orderings represent the same physical routing
    system and differ only in the sequential arrangement of destinations and
    next-hop identifiers in the FIB.

    \item \textbf{Ordering-induced SP.}
    The second strategy represents conventional deterministic shortest-path
    selection in which a global node ordering resolves equal-cost
    alternatives. For a given ordering $\pi$, the selected next hop is
    \begin{equation}
        f_{\pi}(u,t)
        =
        \arg\min_{w\in\mathcal{H}(u,t)}
        \pi(w).
    \end{equation}
    In the implementation, this corresponds to selecting the lowest-ranked
    admissible next hop after the node identifiers have been assigned
    according to the chosen ordering. Unlike the random direct and GCSP
    strategies, the physical shortest-path system generated by this rule may
    therefore change when the node ordering changes. This strategy serves as
    the baseline for the restricted, ordering-induced subset of the
    hop-by-hop shortest-path design space characterized in
    Section~3.5.

    \item \textbf{GCSP / direct hyperbolic-distance selection.}
    The proposed GCSP rule resolves the same admissible next-hop sets using
    destination-dependent hyperbolic geometry,
    \begin{equation}
        f_{\mathrm{GCSP}}(u,t)
        =
        \arg\min_{w\in\mathcal{H}(u,t)}
        d_H(w,t),
    \end{equation}
    as defined in~\eqref{eq:gcsp-selector}. Thus, GCSP directly exploits the complete
    hop-by-hop shortest-path design space while preferring the admissible next
    hop that most closely follows the local decision of unrestricted greedy
    navigation. Because GCSP depends only on graph structure and hyperbolic
    geometry, but not on node identifiers, changing the node ordering
    consistently relabels the same physical GCSP routing system.

\end{enumerate}

These three strategies separate two conceptually different ways of exploiting
shortest-path multiplicity. Ordering-induced SP uses a single global ranking
to resolve all local ties, whereas random direct SP and GCSP make
destination-specific choices directly within $\mathcal{H}(u,t)$. The former
therefore explores only the ordering-realizable subset
$\mathcal{R}_{\mathrm{ORD}}$, while the latter two operate in the complete
hop-by-hop shortest-path space
$\mathcal{R}_{\mathrm{HBH}}=\mathcal{R}_{\mathrm{DIRECT}}$.

For reference, we also consider unrestricted greedy navigation,
\begin{equation}
    g(u,t)
    =
    \arg\min_{w\in N_G(u)}
    d_H(w,t),
\end{equation}
which is not constrained to preserve hop-count shortest paths. Greedy
navigation is not treated as a competing shortest-path strategy, but as an
external geometric reference. Our earlier results showed that, under angular
node ordering, greedy forwarding can produce exceptionally low-entropy
forwarding strings~\cite{ficzere2025greedy}. The comparison therefore
indicates how much of this geometric orderliness can be recovered by GCSP
while retaining an exact shortest-path guarantee.
\subsection{Entropy Measures}
\label{sec:entropy-measures}

We quantify the orderliness of the forwarding patterns using the zero- and
first-order empirical entropies of the node-level forwarding strings, following
our earlier routing-entropy framework
\cite{ficzere2024orderliness,ficzere2025greedy}.

For a fixed node ordering and routing system, let the forwarding string of node
$u$ be
\begin{equation}
    F_u=(a_1,a_2,\ldots,a_N),
\end{equation}
where $a_i$ is the identifier of the next-hop node used by $u$ toward the
destination occupying position $i$ in the ordered address space. As in
Section~2.1, the self-destination entry is included using the convention
$f(u,u)=u$. The alphabet of $F_u$ therefore consists of the identifiers of the
next hops appearing in the forwarding table.

Let $n_j$ denote the number of occurrences of symbol $j$ in $F_u$. The
zero-order empirical entropy is
\begin{equation}
    H_0(F_u)
    =
    \sum_{j}
    \frac{n_j}{N}
    \log_2\frac{N}{n_j},
    \label{eq:H0}
\end{equation}
where symbols with zero frequency make no contribution. Thus, $H_0$ depends
only on the empirical frequency distribution of next-hop identifiers and does
not account for the order in which these identifiers occur in the forwarding
string. It therefore measures the diversity of next-hop usage at node $u$.

To capture sequential organization, we use the first-order empirical entropy.
For each context symbol $t$, define the corresponding context string
\begin{equation}
    C_t(F_u)
    =
    \left(
        a_i \;:\;
        a_{i-1}=t,\;
        1<i\leq N
    \right),
    \label{eq:context-string}
\end{equation}
i.e., $C_t(F_u)$ is the sequence of symbols that immediately follow an
occurrence of $t$ in the forwarding string. The first-order empirical entropy is
then
\begin{equation}
    H_1(F_u)
    =
    \frac{1}{N}
    \sum_t
    |C_t(F_u)|\,
    H_0\!\left(C_t(F_u)\right).
    \label{eq:H1}
\end{equation}
An empty context string contributes zero to the sum.

While $H_0$ characterizes only how frequently different next hops are used,
$H_1$ additionally captures their local sequential predictability. For example,
if destinations forwarded through the same next hop appear in long contiguous
regions of the address space, observing the current next-hop symbol provides
substantial information about the following symbol, and $H_1$ becomes small.
Conversely, strongly interleaved forwarding patterns lead to larger
first-order entropy. Hence, lower $H_1$ corresponds to a more orderly and
potentially more compressible forwarding string.

This distinction is essential in the present experiments. For a routing system
whose physical forwarding decisions are unchanged under a consistent
relabeling, such as GCSP or a fixed random-direct shortest-path realization,
the next-hop frequencies remain unchanged. Consequently, $H_0$ is invariant
under the change from random to angular node ordering. In contrast, $H_1$ may
change substantially because the same forwarding decisions are arranged in a
different sequential order. The difference between the two measures therefore
allows us to distinguish changes in the next-hop distribution from changes in
the sequential organization of the FIB.

For network-level comparisons, we average the node-level entropies over all
nodes,
\begin{equation}
    \overline{H}_q
    =
    \frac{1}{N}
    \sum_{u\in V} H_q(F_u),
    \qquad q\in\{0,1\}.
    \label{eq:mean-entropy}
\end{equation}
All entropy values reported below are measured in bits and, unless stated
otherwise, refer to these network-level means. For ensemble experiments, the
reported values are subsequently averaged over the 20 independent network
realizations.

To quantify the extent to which angular ordering and geometry-aware
shortest-path selection reinforce each other, we additionally define the
\emph{ordering--GCSP interaction gain}. For a given network realization, let
$\overline{H}_1^{\mathrm{Rand,Random}}$ and
$\overline{H}_1^{\mathrm{Ang,Random}}$ denote the mean first-order entropies
of the same random-direct shortest-path system under random and angular node
ordering, respectively. Similarly, let
$\overline{H}_1^{\mathrm{Rand,GCSP}}$ and
$\overline{H}_1^{\mathrm{Ang,GCSP}}$ denote the corresponding values for
GCSP. We define
\begin{equation}
    S
    =
    \left(
        \overline{H}_1^{\mathrm{Rand,GCSP}}
        -
        \overline{H}_1^{\mathrm{Ang,GCSP}}
    \right)
    -
    \left(
        \overline{H}_1^{\mathrm{Rand,Random}}
        -
        \overline{H}_1^{\mathrm{Ang,Random}}
    \right).
    \label{eq:interaction-gain}
\end{equation}

The first term in~\eqref{eq:interaction-gain} measures the reduction in
first-order entropy achieved by angular ordering when shortest-path
multiplicity is resolved by GCSP, while the second term measures the
corresponding ordering gain for an otherwise unstructured random-direct
shortest-path system. Hence, $S$ isolates the additional ordering benefit
that becomes available when the shortest-path choices themselves are aligned
with the hyperbolic geometry.

A positive value of $S$ therefore indicates that angular ordering is more
effective in the GCSP routing system than in the random-direct shortest-path
baseline. Larger values of $S$ correspond to a stronger interaction between
geometry-aware path selection and geometry-aware node ordering. We use this
quantity in the ensemble experiments to examine how the exploitable
shortest-path freedom depends on network density, degree heterogeneity, and
local shortest-path multiplicity.

% ================================================================
\section{Results}
\label{sec:results}
% ================================================================

\subsection{Entropy Reduction by Direct Shortest-Path Selection}
\label{sec:results-baseline}

We begin with the reference ensemble defined by
$N=1000$, $\alpha=1$, and $R=11$, which yields networks with mean degree
close to ten. This intermediate-density setting provides a convenient baseline
for comparing the three shortest-path selection strategies under both random
and angular node ordering.

The ensemble-averaged zero-order entropies for the six
ordering--selection combinations
\[
\{
\text{Rand--Random},
\text{Rand--Indirect},
\text{Rand--GCSP},
\text{Ang--Random},
\text{Ang--Indirect},
\text{Ang--GCSP}
\}
\]
are
\begin{equation}
\overline{H}_0 =
\left(
1.1421,\,
0.5567,\,
0.3872,\,
1.1421,\,
0.5323,\,
0.3872
\right),
\label{eq:baseline-h0}
\end{equation}
whereas the corresponding first-order entropies are
\begin{equation}
\overline{H}_1 =
\left(
1.1084,\,
0.5358,\,
0.3680,\,
0.9602,\,
0.2118,\,
0.0312
\right).
\label{eq:baseline-h1}
\end{equation}

Several observations are immediate. First, explicitly resolving
shortest-path multiplicity already provides a substantial entropy benefit even
without geometry-aware node ordering. Under random ordering, GCSP reduces
the mean first-order entropy from $1.1084$ for random direct selection and
$0.5358$ for ordering-induced shortest-path selection to $0.3680$. Thus,
geometry-aware resolution of the admissible next-hop set improves the
forwarding structure even when the destination identifiers themselves carry
no geometric organization.

The strongest reduction appears when GCSP is combined with angular ordering.
In this case,
\begin{equation}
    \overline{H}_1^{\mathrm{Ang,GCSP}}
    \simeq 0.0312,
\end{equation}
compared with
\begin{equation}
    \overline{H}_1^{\mathrm{Ang,Indirect}}
    \simeq 0.2118
\end{equation}
for ordering-induced shortest-path selection and
\begin{equation}
    \overline{H}_1^{\mathrm{Ang,Random}}
    \simeq 0.9602
\end{equation}
for random direct selection. Relative to these two angular-order baselines,
GCSP therefore lowers the mean first-order entropy by approximately
$85.3\%$ and $96.8\%$, respectively.

Equally important is the interaction between path selection and node ordering.
For the same physical GCSP routing system, changing from random to angular
ordering reduces
\begin{equation}
    \overline{H}_1:
    \qquad
    0.3680 \longrightarrow 0.0312,
\end{equation}
corresponding to a reduction of approximately $91.5\%$.
By comparison, angular ordering reduces the first-order entropy of the
random-direct system only from $1.1084$ to $0.9602$, and that of the
ordering-induced system from $0.5358$ to $0.2118$.
Hence, the exceptionally low entropy of angular GCSP cannot be attributed
to either node ordering or shortest-path selection alone; it results from the
combination of geometry-aware decisions in the path-selection and
destination-ordering dimensions.

The zero-order results provide an additional consistency check. For GCSP,
\begin{equation}
    \overline{H}_0^{\mathrm{Rand,GCSP}}
    =
    \overline{H}_0^{\mathrm{Ang,GCSP}}
    \simeq 0.3872,
\end{equation}
as expected from the relabeling equivariance discussed in
Section~\ref{sec:node-orderings}. The physical destination-to-next-hop
assignment is unchanged by the reordering, whereas the first-order entropy
changes by more than an order of magnitude. This indicates that the dominant
gain produced by angular ordering is not a change in next-hop frequency
diversity, but a strong increase in the sequential regularity of the forwarding
strings.

These baseline results establish that direct geometry-aware resolution of
shortest-path multiplicity can produce substantially more orderly forwarding
patterns than conventional ordering-induced shortest-path selection. The next
subsection examines the distinction between routing-induced and
ordering-induced entropy reductions in more detail.

\subsection{Separating Routing and Ordering Effects}
\label{sec:results-ordering}

The baseline results reveal that the entropy reduction observed for
angular GCSP consists of two conceptually distinct effects. The
shortest-path selection rule determines how destinations are partitioned
among physical next hops, whereas the node ordering determines how these
destination classes are arranged along the forwarding string. The
difference between $H_0$ and $H_1$ allows these effects to be separated
experimentally.

This distinction is particularly transparent for routing systems whose
physical forwarding decisions are independent of node identifiers. As
described in Section~\ref{sec:node-orderings}, both the random-direct and
GCSP systems are first constructed in the original labeling and are then
consistently relabeled under random and angular ordering. Consequently,
the number of destinations assigned to each physical next hop remains
unchanged. Their zero-order entropies must therefore be invariant under
the change of ordering.

The measurements confirm this property exactly. For the reference
ensemble,
\begin{equation}
    \overline{H}_0^{\mathrm{Rand,Random}}
    =
    \overline{H}_0^{\mathrm{Ang,Random}}
    \simeq 1.1421,
\end{equation}
while for GCSP,
\begin{equation}
    \overline{H}_0^{\mathrm{Rand,GCSP}}
    =
    \overline{H}_0^{\mathrm{Ang,GCSP}}
    \simeq 0.3872.
\end{equation}
Hence, angular ordering does not alter the next-hop frequency distribution
of either physical routing system.

The corresponding first-order entropies behave very differently. For
random-direct shortest-path selection, angular ordering changes
\begin{equation}
    \overline{H}_1:
    \qquad
    1.1084
    \longrightarrow
    0.9602,
\end{equation}
which represents a comparatively moderate reduction. For GCSP, however,
the same change of node ordering produces
\begin{equation}
    \overline{H}_1:
    \qquad
    0.3680
    \longrightarrow
    0.0312.
\end{equation}
Thus, while the next-hop frequencies are completely unchanged, the
first-order entropy decreases by more than $90\%$. The gain must therefore
originate from the sequential organization of the same physical forwarding
decisions: angular ordering places destinations that are mapped by GCSP to
the same or related next hops into substantially more contiguous regions of
the FIB.

The ordering-induced shortest-path system behaves differently because the
node ordering is also part of the path-selection mechanism. Changing from
random to angular ordering therefore changes not only the representation of
the forwarding strings but potentially the physical shortest-path system
itself. Correspondingly, its zero-order entropy decreases from approximately
$0.5567$ to $0.5323$, while its first-order entropy decreases much more
strongly, from $0.5358$ to $0.2118$. Hence, in this case the measured
entropy change contains both a routing-selection component and a sequential
ordering component.

To quantify the pure ordering effect on first-order entropy, define for a
selection strategy $X$
\begin{equation}
    \Delta_{\mathrm{ord}}^{X}
    =
    \overline{H}_1^{\mathrm{Rand},X}
    -
    \overline{H}_1^{\mathrm{Ang},X}.
\end{equation}
For the reference ensemble,
\begin{equation}
    \Delta_{\mathrm{ord}}^{\mathrm{Random}}
    \simeq 0.1482,
    \qquad
    \Delta_{\mathrm{ord}}^{\mathrm{GCSP}}
    \simeq 0.3368.
\end{equation}
Accordingly, the ordering--GCSP interaction gain defined in
Section~\ref{sec:entropy-measures} is
\begin{equation}
    S
    =
    \Delta_{\mathrm{ord}}^{\mathrm{GCSP}}
    -
    \Delta_{\mathrm{ord}}^{\mathrm{Random}}
    \simeq 0.1886.
\end{equation}
The positive interaction gain shows that angular ordering is substantially
more effective once shortest-path multiplicity has first been resolved in a
geometry-aware manner.

These observations suggest that GCSP and angular ordering act on
complementary aspects of the forwarding structure. GCSP uses the available
shortest-path freedom to organize the destination-to-next-hop assignment
according to hyperbolic geometry, while angular ordering converts this
geometric organization into sequential regularity in the FIB. The next
subsection investigates whether the strength of this interaction varies
systematically with the amount of shortest-path multiplicity available in
the network.

\subsection{Density, Shortest-Path Multiplicity, and Interaction Gain}
\label{sec:results-density}

We next examine how the benefit of combining angular ordering with GCSP
depends on the amount of shortest-path freedom present in the network. For
this purpose, we use the density sweep with $N=1000$ and $\alpha=1$, varying
the hyperbolic distance threshold as
\begin{equation}
    R\in\{9,10,11,12\}.
\end{equation}
Each setting contains 20 independent network realizations. Increasing $R$ progressively reduces network density: the ensemble-average degree decreases from $\langle k\rangle=27.95$ at $R=9$ to $17.09$, $10.19$, and $6.37$ at $R=10$, $11$, and $12$, respectively.

The change in density is accompanied by a pronounced change in
shortest-path multiplicity. We quantify this using both the fraction
$P_{\mathrm{multi}}$ of node--destination pairs with more than one admissible
shortest-path next hop and the mean local shortest-path multiplicity
$\overline{m}$. The ensemble-average values are summarized in
Table~\ref{tab:density-multiplicity}.

\begin{table}[t]
    \centering
    \caption{Network density, shortest-path multiplicity, and
    ordering--GCSP interaction gain across the density sweep.
    Values are ensemble averages over 20 network realizations.}
    \label{tab:density-multiplicity}
    \begin{tabular}{c c c c c c}
        \hline
        $R$ &
        $\langle k\rangle$ &
        $P_{\mathrm{multi}}$ &
        $\overline{m}$ &
        $\overline{H}_1^{\mathrm{Ang,GCSP}}$ &
        $S$ \\
        \hline
         9 & 27.9515 & 0.7106 & 4.5405 & 0.0665 & 0.8808 \\
        10 & 17.0869 & 0.6553 & 3.0580 & 0.0451 & 0.4383 \\
        11 & 10.1931 & 0.4818 & 2.0291 & 0.0312 & 0.1887 \\
        12 &  6.3705 & 0.3182 & 1.5126 & 0.0226 & 0.0763 \\
        \hline
    \end{tabular}
\end{table}

Both multiplicity measures decrease monotonically as the networks become
sparser. In the densest ensemble, $R=9$, approximately $71\%$ of the local
routing decisions admit more than one shortest-path-compatible next hop and
the mean multiplicity is $\overline{m}\simeq4.54$. At $R=12$, these values
decrease to approximately $32\%$ and $\overline{m}\simeq1.51$,
respectively. Thus, increasing density does not merely add edges, but also
substantially enlarges the set of shortest-path alternatives available to a
destination-based routing system.

The ordering--GCSP interaction gain follows the same trend. Its
ensemble-average value decreases from
\begin{equation}
    S\simeq0.881
    \qquad\text{at }R=9
\end{equation}
to
\begin{equation}
    S\simeq0.076
    \qquad\text{at }R=12.
\end{equation}
Hence, the additional benefit obtained by combining geometry-aware
shortest-path selection with geometry-aware node ordering is strongest in
the ensembles providing the richest set of shortest-path alternatives.

\begin{figure*}[t]
    \centering
    \begin{minipage}[t]{0.49\textwidth}
        \centering
        \includegraphics[width=\linewidth]
        {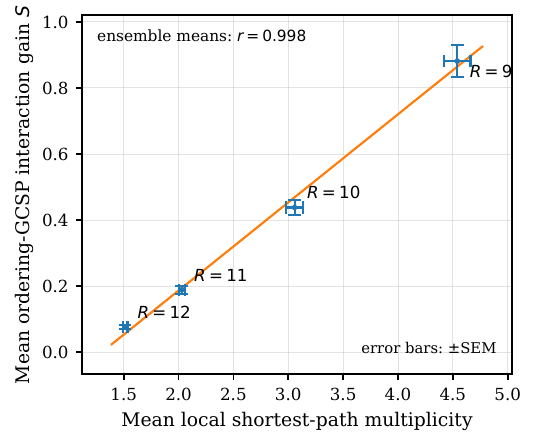}
    \end{minipage}
    \hfill
    \begin{minipage}[t]{0.49\textwidth}
        \centering
        \includegraphics[width=\linewidth]
        {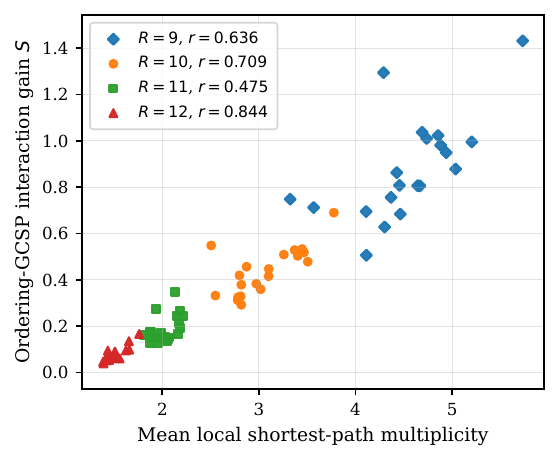}
    \end{minipage}

    \caption{
    Relationship between local shortest-path multiplicity and the
    ordering--GCSP interaction gain for the four density ensembles.
    \emph{Left:} ensemble means of $S$ versus mean local shortest-path
    multiplicity $\overline{m}$; error bars show $\pm$SEM over the 20
    realizations in both dimensions. The four ensemble means exhibit a
    strong monotonic association ($r=0.998$).
    \emph{Right:} the same relationship for the individual network
    realizations. Positive correlations are observed separately within all
    four density regimes ($r=0.636$, $0.709$, $0.475$, and $0.844$ for
    $R=9,10,11,12$, respectively).
    }
    \label{fig:multiplicity_synergy}
\end{figure*}

Figure~\ref{fig:multiplicity_synergy} examines this relationship directly.
At the ensemble level, mean local shortest-path multiplicity and interaction
gain are almost perfectly monotonically associated, with Pearson correlation
$r=0.998$. Since this comparison contains only four ensemble means, the
correlation should be interpreted descriptively rather than as evidence for
a particular scaling law. More importantly, the relationship is also visible
within the individual density regimes. Across the 20 realizations of each
ensemble, the correlations between $\overline{m}$ and $S$ are $0.636$,
$0.709$, $0.475$, and $0.844$ for $R=9,10,11,12$, respectively. The
positive association is therefore not solely produced by the separation
between the four ensemble means.

These results support the interpretation that shortest-path multiplicity
constitutes an exploitable routing resource. When only a small number of
shortest-path alternatives is available, different deterministic
shortest-path selection mechanisms necessarily produce similar routing
systems. As local multiplicity increases, however, the admissible
hop-by-hop shortest-path design space becomes richer, providing GCSP with
greater freedom to align forwarding decisions with the underlying
hyperbolic geometry. Angular ordering can then translate this geometric
alignment into increased sequential regularity of the FIB.

An important distinction is that a larger interaction gain does not imply a
smaller absolute routing entropy. In fact,
$\overline{H}_1^{\mathrm{Ang,GCSP}}$ increases from approximately $0.0226$
at $R=12$ to $0.0665$ at $R=9$, even though $S$ increases by more than an
order of magnitude. Denser networks inherently provide a richer and more
diverse forwarding environment, and can therefore have higher residual
entropy even after optimization. At the same time, their larger
shortest-path multiplicity creates substantially more \emph{optimization
potential}, as reflected by the interaction gain. Absolute entropy and
exploitable shortest-path freedom should therefore be regarded as distinct
properties.

The density sweep establishes a robust association between structural
redundancy, shortest-path multiplicity, and the additional gain achievable by
geometry-aware routing and ordering. It does not, however, determine whether
this effect is driven simply by the number of edges or also by how those
edges are organized within the network. We address this distinction next by
varying degree heterogeneity while keeping the mean degree approximately
constant.

\subsection{Degree Heterogeneity at Controlled Network Density}
\label{sec:results-alpha}

The density sweep demonstrated that larger shortest-path multiplicity is
associated with a stronger ordering--GCSP interaction gain. Since network
density, shortest-path multiplicity, and structural heterogeneity may all vary
simultaneously when $R$ is changed, this observation leaves open whether the
effect is primarily driven by the number of links or by their structural
organization. To separate these factors, we next vary the radial-distribution
parameter $\alpha$ while keeping the mean degree approximately constant.

We consider five ensembles with
\begin{equation}
    \alpha\in\{0.6,0.7,0.8,0.9,1.0\},
\end{equation}
each containing 20 realizations with $N=1000$. The distance threshold $R$
is adjusted separately for each ensemble so that the average degree remains
close to ten. The realized ensemble-average degrees are
\begin{equation}
    \langle k\rangle
    =
    9.70,\;
    10.39,\;
    10.12,\;
    10.03,\;
    10.19,
\end{equation}
respectively. The $\alpha=1$ ensemble coincides with the $R=11$ reference
ensemble used in the preceding experiments.

Despite the nearly constant mean degree, the internal organization of the
networks changes substantially. Smaller values of $\alpha$ produce more
heterogeneous, core-heavy networks, as reflected by the coefficient of
variation of the degree distribution,
\begin{equation}
    CV_k =
    \frac{\sigma_k}{\langle k\rangle}.
\end{equation}
Its ensemble-average value decreases monotonically from approximately $2.54$
at $\alpha=0.6$ to $1.26$ at $\alpha=1$. The same tendency is observed for
the normalized second moment
\begin{equation}
    \frac{\langle k^2\rangle}{\langle k\rangle^2},
\end{equation}
which decreases from approximately $7.55$ to $2.69$. The relevant
ensemble-level statistics are summarized in
Table~\ref{tab:alpha-heterogeneity}.

\begin{table*}[t]
    \centering
    \caption{Degree heterogeneity, local shortest-path multiplicity, and
    ordering--GCSP interaction gain in the $\alpha$ sweep. The mean degree is
    kept close to ten by adjusting the distance threshold separately for each
    ensemble. Values are averages over 20 network realizations.}
    \label{tab:alpha-heterogeneity}
    \begin{tabular}{c c c c c c}
        \hline
        $\alpha$ &
        $\langle k\rangle$ &
        $CV_k$ &
        $\langle k^2\rangle/\langle k\rangle^2$ &
        $\overline{m}$ &
        $S$ \\
        \hline
        0.6 &  9.7037 & 2.5385 & 7.5548 & 2.2917 & 0.4637 \\
        0.7 & 10.3923 & 2.1654 & 5.8189 & 2.2817 & 0.4042 \\
        0.8 & 10.1225 & 1.7049 & 4.0275 & 2.2282 & 0.3092 \\
        0.9 & 10.0313 & 1.3352 & 2.8492 & 2.0912 & 0.2176 \\
        1.0 & 10.1931 & 1.2588 & 2.6889 & 2.0291 & 0.1887 \\
        \hline
    \end{tabular}
\end{table*}

Importantly, the change in degree heterogeneity is accompanied by a systematic
change in the available shortest-path freedom. The mean local shortest-path
multiplicity decreases from
\begin{equation}
    \overline{m}\simeq2.29
    \qquad\text{at }\alpha=0.6
\end{equation}
to
\begin{equation}
    \overline{m}\simeq2.03
    \qquad\text{at }\alpha=1.
\end{equation}
Although this variation is more modest than that observed in the density
sweep, it occurs while the mean degree remains essentially unchanged.
Hence, networks having similar numbers of links can nevertheless provide
different amounts of local shortest-path multiplicity depending on how those
links are distributed.

The ordering--GCSP interaction gain changes much more strongly across the
same ensembles. Its mean value decreases from approximately
\begin{equation}
    S=0.464
    \qquad\text{at }\alpha=0.6
\end{equation}
to
\begin{equation}
    S=0.189
    \qquad\text{at }\alpha=1.
\end{equation}
Thus, the more heterogeneous ensembles exhibit substantially greater
additional benefit from combining geometry-aware shortest-path selection with
angular node ordering, despite having approximately the same mean degree.

\begin{figure*}[t]
    \centering
    \begin{minipage}[t]{0.49\textwidth}
        \centering
        \includegraphics[width=\linewidth]
        {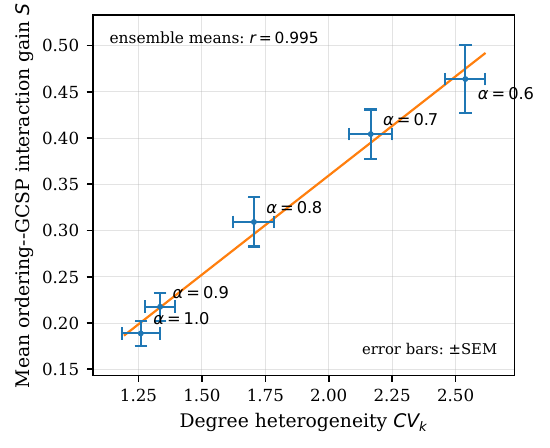}
    \end{minipage}
    \hfill
    \begin{minipage}[t]{0.49\textwidth}
        \centering
        \includegraphics[width=\linewidth]
        {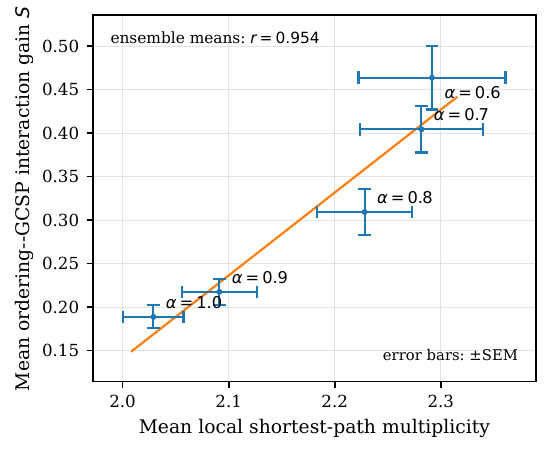}
    \end{minipage}

    \caption{
    Effect of degree heterogeneity and shortest-path multiplicity on the
    ordering--GCSP interaction gain at approximately fixed network density.
    Five ensembles with $N=1000$, 20 realizations each, and
    $\alpha\in\{0.6,0.7,0.8,0.9,1.0\}$ are considered, while the average
    degree is maintained close to $\langle k\rangle\simeq10$.
    \emph{Left:} ensemble-mean interaction gain $S$ versus degree
    heterogeneity, quantified by $CV_k$. Increasing heterogeneity is strongly
    associated with increasing interaction gain ($r=0.995$ across the five
    ensemble means).
    \emph{Right:} interaction gain versus mean local shortest-path
    multiplicity $\overline{m}$, showing a similarly strong positive
    association ($r=0.954$).
    Error bars indicate $\pm$SEM over the 20 realizations in both dimensions.
    }
    \label{fig:alpha_heterogeneity_multiplicity_synergy}
\end{figure*}

Figure~\ref{fig:alpha_heterogeneity_multiplicity_synergy} makes these
relationships explicit. Across the five ensemble means, the Pearson
correlation between degree heterogeneity and interaction gain is
\begin{equation}
    r(CV_k,S)=0.995,
\end{equation}
while the corresponding correlation between mean local shortest-path
multiplicity and interaction gain is
\begin{equation}
    r(\overline{m},S)=0.954.
\end{equation}
The normalized second moment provides a consistent alternative measure of
heterogeneity and is likewise strongly associated with the interaction gain.
Thus, the observed trend is not specific to the particular choice of
$CV_k$ as a heterogeneity metric.

The relationships are also visible within the individual ensembles. At the
realization level, the correlations between $\overline{m}$ and $S$ are
approximately $0.580$, $0.561$, $0.793$, $0.743$, and $0.475$ for
$\alpha=0.6,0.7,0.8,0.9,1.0$, respectively. Similarly, the corresponding
correlations between $CV_k$ and $S$ remain positive in all five ensembles.
Hence, as in the density sweep, the observed associations are not solely
created by differences between ensemble means.

Taken together with the results of Section~\ref{sec:results-density}, these
experiments show that shortest-path multiplicity is not determined by edge
density alone. Increased structural redundancy can arise either from adding
more links, as in the $R$ sweep, or from organizing a comparable number of
links into a more heterogeneous, core-heavy topology, as in the $\alpha$
sweep. Both mechanisms are associated with increased local shortest-path
multiplicity and with a larger ordering--GCSP interaction gain.

These observations are consistent with the following structural picture:
topological redundancy creates shortest-path degeneracy, shortest-path
degeneracy enlarges the admissible hop-by-hop routing space, and this
additional freedom can be exploited by GCSP to align shortest-path forwarding
with the hyperbolic geometry. Angular ordering can subsequently convert this
geometric alignment into sequential regularity of the FIB. The present
experiments establish strong empirical associations along this chain; they do
not by themselves imply a unique causal mechanism.

Having established how network structure affects the available optimization
freedom, we finally compare the resulting GCSP forwarding patterns with
unrestricted greedy navigation, which provides the geometric reference
motivating the proposed selection rule.

\subsection{Internet AS Validation}
\label{subsec:as-validation}

We finally examine whether the main relationships observed in the controlled
synthetic ensembles persist in an empirically observed complex network. For
this purpose, we use AS1000, the induced subgraph of the 1,000
smallest-radial-coordinate nodes of the hyperbolically embedded Internet AS
topology described in Section~\ref{sec:network-data} and visualized in
Fig.~\ref{fig:as1000-topology}. In contrast to the preceding ensemble
experiments, AS1000 represents a single empirical topology and is therefore
used as an external validation case rather than as an additional controlled
parameter sweep.

AS1000 exhibits substantial local shortest-path freedom. Its mean degree is
$\langle k\rangle=21.27$, the mean local shortest-path multiplicity is
$\overline m=4.10$, and
$P_{\mathrm{multi}}=0.712$. Thus, more than $71\%$ of all ordered
node--destination pairs admit more than one shortest-path-compatible next hop.
The amount of locally exploitable multiplicity is therefore comparable to that
observed in the denser synthetic ensembles.

Table~\ref{tab:as1000-entropies} summarizes the forwarding entropies obtained
with the three shortest-path selection strategies and unrestricted greedy
navigation under random and angular node ordering.

\begin{table}[t]
\centering
\caption{
Network-averaged forwarding entropies for AS1000 under random and hyperbolic
angular node ordering.
}
\label{tab:as1000-entropies}
\begin{tabular}{lcccc}
\toprule
Routing strategy &
$\overline H_0^{\mathrm{Rand}}$ &
$\overline H_1^{\mathrm{Rand}}$ &
$\overline H_0^{\mathrm{Ang}}$ &
$\overline H_1^{\mathrm{Ang}}$ \\
\midrule
Random direct SP    & 2.98  & 2.70 & 2.98  & 2.36   \\
Ordering-induced SP & 1.89  & 1.60 & 1.63  & 0.96   \\
GCSP                & 1.23  & 1.15 & 1.23  & 0.1772 \\
Greedy              & 1.958 & 1.77 & 1.958 & 0.135  \\
\bottomrule
\end{tabular}
\end{table}

The entropy pattern closely follows the behavior observed in the synthetic
networks. Under random ordering, GCSP already produces a lower first-order
entropy, $\overline H_1=1.15$, than ordering-induced shortest-path routing
($1.60$) and random-direct selection ($2.70$). The difference becomes much
more pronounced under angular ordering. Random-direct shortest-path routing
gives $\overline H_1=2.36$, ordering-induced routing reduces this to $0.96$,
whereas GCSP reaches only $0.1772$. Relative to the ordering-induced and
random-direct shortest-path baselines, respectively, GCSP therefore reduces
the angular first-order entropy by approximately $81.5\%$ and $92.5\%$.

The zero-order values again separate this effect from changes in next-hop
frequency. For GCSP,
$\overline H_0^{\mathrm{Rand}}=\overline H_0^{\mathrm{Ang}}=1.23$,
while the corresponding first-order entropy decreases from $1.15$ to
$0.1772$. The same zero-order invariance holds for the fixed random-direct
routing system. Thus, angular ordering does not change the physical
destination-to-next-hop assignment in these cases, but reorganizes the same
forwarding decisions into a substantially more predictable sequential
structure. Ordering-induced routing behaves differently: its zero-order
entropy changes from $1.89$ to $1.63$, consistently with the fact that the
global ordering also participates in the shortest-path selection itself.

The interaction between geometry-aware path selection and angular ordering is
also strong on the empirical topology. The ordering--GCSP interaction gain is

\begin{equation}
S
=
(1.15-0.1772)-(2.70-2.36)
=
0.6328.
\label{eq:as1000-interaction}
\end{equation}

Together with $\overline m=4.10$, this places AS1000 in the same
high-multiplicity, high-interaction regime as the denser synthetic networks.
For comparison, the $R=9$ and $R=10$ synthetic ensembles have
$(\overline m,S)=(4.54,0.881)$ and $(3.06,0.438)$, respectively.
The empirical AS point lies between these two ensemble means in both
quantities. Although a single real network cannot establish a general scaling
relation, this agreement provides an independent indication that the
association between locally available shortest-path freedom and the additional
benefit of geometry-aware selection is not restricted to the synthetic
generative model.

Unrestricted greedy navigation provides a further reference for the strength
of the effect. Under angular ordering, greedy navigation attains
$\overline H_1=0.135$, compared with $0.1772$ for GCSP and $0.96$ for
ordering-induced shortest-path routing. The absolute difference between GCSP
and greedy navigation is therefore only $0.0422$ bits. Relative to the
ordering-induced--greedy entropy gap, GCSP recovers

\begin{equation}
\frac{0.96-0.1772}{0.96-0.135}
\simeq 0.949,
\end{equation}

or approximately $95\%$ of the entropy reduction, while retaining an exact
minimum-hop guarantee.

Interestingly, this proximity in first-order entropy is not explained by
similar next-hop frequency distributions. Under angular ordering, greedy
navigation has substantially larger zero-order entropy than GCSP,
$1.958$ versus $1.23$, while their first-order entropies are much closer.
Low first-order entropy therefore does not simply result from concentrating
traffic onto a smaller set of next hops. Rather, the AS experiment supports
the interpretation that geometry-aware selection and angular ordering create
a highly predictable sequential organization of forwarding decisions.

Overall, AS1000 reproduces the central phenomena identified in the controlled
ensembles: substantial local shortest-path multiplicity provides room for
destination-dependent geometric selection, angular ordering strongly exposes
the resulting geometric coherence, and GCSP approaches the forwarding
orderliness of unrestricted greedy navigation while remaining entirely within
the exact shortest-path routing space.

% ================================================================
\section{Discussion}
\label{sec:discussion}
% ================================================================

\subsection{Geometric Origin of the Low-Entropy Forwarding Structure}
\label{sec:discussion-geometric-origin}

The unusually low first-order entropy obtained when GCSP is combined with
angular node ordering can be understood as the interaction of two distinct
forms of geometric organization. GCSP acts on the \emph{physical forwarding
decisions}: among all next hops that preserve exact shortest-path routing, it
selects the one that is hyperbolically closest to the destination. Angular
ordering, in contrast, acts on the \emph{representation} of those decisions:
destinations that are close in the similarity dimension of the embedding are
placed next to each other in the forwarding string. The two mechanisms
therefore operate on different objects but are driven by the same latent
geometry.

This common geometric reference is the key to their compatibility. Consider a
fixed forwarding node $u$ and two destinations $t_1$ and $t_2$ located close
to each other in angular space. Their hyperbolic relations to the neighbors of
$u$ are also likely to be similar. If the sets of shortest-path-compatible
next hops for the two destinations overlap, GCSP will often prefer the same
neighbor, or geometrically related neighbors, for both destinations. More
generally, as the destination moves gradually through angular space, the
identity of the preferred admissible next hop is expected to change in a
structured rather than arbitrary manner. The resulting destination-to-next-hop
mapping therefore tends to contain geometrically coherent regions.

Angular ordering exposes this coherence directly. Destinations belonging to
the same or similar geometric regions become consecutive in the identifier
space, and the corresponding next-hop symbols become clustered in the
forwarding string. Such clustering may appear as long runs of identical
symbols, but low first-order entropy does not require perfect runs: repeated
local transition patterns and predictable changes between next hops are
sufficient to make the next symbol highly dependent on its predecessor. This
is why the effect is captured much more strongly by first-order entropy than
by a frequency-only measure.

The distinction between zero- and first-order entropy observed in the
experiments supports this interpretation. A consistent relabeling of a fixed
GCSP routing system leaves the destination counts assigned to each physical
next hop unchanged and therefore preserves zero-order entropy. Nevertheless,
angular ordering can strongly reduce first-order entropy. The improvement must
therefore arise from a reorganization of the same forwarding symbols rather
than from a more concentrated next-hop frequency distribution. In other words,
angular ordering does not create additional forwarding regularity in the
frequency domain; it reveals regularity that is already latent in the
geometry-aware destination-to-next-hop assignment.

This mechanism also explains why GCSP is naturally related to greedy
navigation. Unrestricted greedy forwarding always chooses the neighbor that is
geometrically closest to the destination, and therefore generates a strongly
geometry-aligned forwarding map. GCSP applies the same preference only within
the subset of neighbors that preserve the shortest-path constraint. It can
thus be interpreted as a projection of greedy navigation onto the admissible
shortest-path decision set. Whenever the greedy-preferred direction is also
compatible with a shortest path, GCSP reproduces that choice exactly; when it
is not, GCSP selects the geometrically closest alternative among the remaining
shortest-path-compatible next hops.

This viewpoint helps clarify why shortest-path multiplicity is important. If
only one shortest-path-compatible next hop exists, the geometry has no
selection freedom and GCSP coincides with any other deterministic
shortest-path rule. As additional admissible next hops become available, GCSP
can increasingly preserve the geometric coherence characteristic of greedy
navigation while still enforcing exact hop-count optimality. Angular ordering
can then convert this additional geometric coherence into sequential
regularity of the forwarding strings.

The observed low entropy should therefore not be attributed to either
geometric path selection or angular ordering in isolation. Rather, it emerges
from their alignment: GCSP organizes the physical routing decisions according
to the destination geometry, while angular ordering organizes the destination
space according to the same geometry. The resulting forwarding representation
is regular because both stages preserve, in different forms, the same latent
similarity structure of the network.

\subsection{Shortest-Path Multiplicity as a Routing Resource}
\label{sec:discussion-sp-resource}

A central implication of our results is that shortest-path multiplicity should
not be viewed merely as an ambiguity to be resolved by an arbitrary
tie-breaking rule. Whenever several next hops preserve exact shortest-path
routing toward the same destination, the network exposes a genuine degree of
freedom in the construction of the forwarding system. Different deterministic
resolutions of these local alternatives can lead to markedly different global
forwarding structures, even though all resulting routes remain minimum-hop.

This viewpoint is conceptually different from the traditional use of
equal-cost multipath. In ECMP-style routing, multiplicity is primarily exploited
to distribute traffic over several equivalent paths. Here, by contrast, we use
the same structural freedom to select a single deterministic routing system
whose forwarding representation is more regular. The resource is therefore
not path diversity itself, but the possibility of choosing among many
equally valid shortest-path realizations according to an additional design
objective.

The importance of this freedom is amplified by its combinatorial nature. Even
moderate local multiplicities can generate a very large global family of valid
hop-by-hop shortest-path systems, because independent admissible choices are
available across many node--destination pairs. The product-form size of this
routing space, characterized in Section~\ref{sec:sp-multiplicity}, illustrates
that shortest-path degeneracy can represent substantial latent flexibility even
when the average number of alternatives per local decision is not large.
Consequently, a conventional implementation that selects one shortest-path tree
through fixed tie breaking may expose only a very small portion of the routing
systems that are equally valid from the perspective of hop-count optimality.

The distinction between global ordering-based tie breaking and
destination-dependent selection is particularly important in this respect. A
single global ordering couples many local decisions through the same ranking
rule and therefore restricts the realizable routing systems. Direct selection,
in contrast, treats the admissible set for each node--destination pair
explicitly and can adapt the decision to destination-specific structure. GCSP
uses precisely this additional flexibility: it resolves local multiplicity
according to geometric proximity to the destination rather than according to a
global identifier order.

The experiments indicate that this additional freedom is not merely formal.
When shortest-path multiplicity is larger, the ordering--GCSP interaction gain
is consistently larger as well. This suggests that multiplicity acts as an
\emph{optimization budget}: if only one admissible next hop exists, no
selection mechanism can change the forwarding decision, whereas richer
admissible sets allow the routing system to be shaped more strongly according
to an external structural criterion such as geometry. The value of multiplicity
therefore lies not only in redundancy or resilience, but also in the amount of
routing structure that can be deliberately engineered without sacrificing
shortest-path optimality.

This interpretation also changes how deterministic shortest-path routing can be
conceptualized. Rather than treating a shortest-path routing system as a
uniquely determined object produced by a shortest-path algorithm, it is more
useful to regard shortest-path computation as defining a family of admissible
forwarding systems, within which a secondary optimization objective can be
applied. In the present work that secondary objective is forwarding
orderliness, but the same design space could in principle support other goals,
such as balancing state concentration, improving robustness, reducing update
complexity, or combining several objectives.

Shortest-path multiplicity is therefore not merely a side effect of network
redundancy. It is a structural routing resource that can be converted into
design freedom. The next subsection considers where this resource originates
in the network topology and why both density and degree heterogeneity can
substantially affect the amount of entropy-reduction potential available to a
geometry-aware selection rule.

\subsection{Structural Origins of Entropy-Reduction Potential}
\label{sec:discussion-structural-origins}

The two ensemble studies suggest that the entropy-reduction potential exposed
by shortest-path multiplicity has a structural origin. In the density sweep,
increasing the number of links enlarges the set of locally admissible
shortest-path next hops and thereby increases the freedom available to GCSP.
The controlled $\alpha$ sweep shows, however, that this effect cannot be
reduced to edge density alone. Networks with nearly identical mean degree can
still exhibit substantially different shortest-path multiplicity and
interaction gain when their degree heterogeneity and core organization differ.

These observations point to a broader distinction between \emph{edge
redundancy} and \emph{structural redundancy}. Adding links is one way to
create alternative shortest paths, but the placement of those links is equally
important. In a heterogeneous, core-heavy topology, a relatively small set of
high-degree inner nodes can participate in many alternative shortest routes
between peripheral regions. Such organization can create extensive path
degeneracy without requiring a comparable increase in the total number of
edges. Thus, two networks with similar average degree may expose very
different amounts of shortest-path routing freedom.

A useful conceptual chain emerging from the experiments is
\begin{equation}
    \text{structural redundancy}
    \;\longrightarrow\;
    \text{shortest-path degeneracy}
    \;\longrightarrow\;
    \text{routing freedom}
    \;\longrightarrow\;
    \text{geometry-aware alignment}
    \;\longrightarrow\;
    \text{sequential regularity}.
    \label{eq:structural-chain}
\end{equation}
The first two links in this chain are topological: network structure determines
how many equivalent minimum-hop alternatives are available. The next step is
algorithmic: GCSP uses this freedom to choose forwarding decisions that are
more compatible with the latent geometry. Finally, angular ordering converts
this geometric coherence into a more predictable forwarding-string
representation.

The experiments support this picture from two complementary directions.
Changing $R$ primarily modifies the overall amount of connectivity and hence
the abundance of alternative shortest paths. Changing $\alpha$ at controlled
mean degree instead modifies where connectivity is concentrated, producing
different levels of degree heterogeneity and core prominence. Both
interventions affect the amount of exploitable shortest-path freedom, which
suggests that routing multiplicity is governed by more than a single scalar
topological quantity such as mean degree.

This distinction also clarifies why absolute routing entropy and
entropy-reduction potential need not vary in the same direction. A sparse
network may already possess a highly constrained and therefore low-entropy
forwarding structure, simply because few routing alternatives exist. Such a
network can nevertheless offer little scope for further optimization. A denser
or more structurally redundant network may have a larger absolute forwarding
entropy, while simultaneously providing a much larger family of admissible
shortest-path systems from which a geometry-aware rule can select. The
ordering--GCSP interaction gain is intended to capture this latter property:
not how small the forwarding entropy already is, but how much additional
structure can be extracted from the available shortest-path freedom.

This perspective suggests that shortest-path multiplicity may serve as a
useful intermediate descriptor between network topology and forwarding-state
complexity. Traditional structural measures such as mean degree, degree
variance, or core size characterize the network itself, whereas routing
entropy characterizes a particular forwarding realization. Local
shortest-path multiplicity connects these two levels: it describes how much
freedom the topology provides before a particular deterministic routing system
is chosen. Understanding this intermediate layer may therefore be useful for
predicting when routing-state optimization is likely to be effective.

At the same time, the present experiments establish associations rather than
a complete causal decomposition. Degree heterogeneity, core structure,
clustering, and other forms of redundancy covary in hyperbolic network
ensembles, and several of these features may contribute simultaneously to
shortest-path degeneracy. A more complete structural theory would need to
identify which topological motifs or mesoscopic organizations are primarily
responsible for creating useful shortest-path alternatives. Nevertheless, the
combined density and heterogeneity experiments indicate that the relevant
resource is not simply ``more edges,'' but the richer set of equivalent
routing choices induced by how those edges are organized.

\subsection{Beyond Hyperbolic Embeddings}
\label{sec:discussion-beyond-hyperbolic}

Although GCSP is formulated here using hyperbolic distance, the underlying
principle is more general than hyperbolic geometry itself. The essential
ingredients are: (i) a set of next hops that are already guaranteed to preserve
shortest-path routing, and (ii) an additional destination-dependent structural
criterion that can rank these admissible alternatives. Hyperbolic distance is
particularly effective in the present setting because it provides a compact
latent representation of hierarchy and similarity, but it is not the only
possible source of such information.

This suggests a broader class of shortest-path selection rules of the form
\begin{equation}
    f_{\Psi}(u,t)
    =
    \arg\min_{w\in\mathcal{H}(u,t)}
    \Psi(w,t),
    \label{eq:generic-structural-selector}
\end{equation}
where $\Psi(w,t)$ is any structural dissimilarity or destination-dependent
cost defined independently of hop-count shortest-path feasibility. Since the
selection is still restricted to $\mathcal{H}(u,t)$, the exact shortest-path
guarantee is preserved regardless of the particular choice of $\Psi$. The
role of the secondary criterion is only to determine which member of the
admissible shortest-path family is selected.

One natural embedding-free candidate follows from our earlier work on
address-space optimization~\cite{korosi2020memory}. There, hierarchical
clustering of the graph was used to construct a dendrogram whose post-order
traversal produced node identifiers with low routing entropy. The same
hierarchical representation could potentially be used not only for destination
ordering but also for shortest-path selection. For example, among the
admissible next hops in $\mathcal{H}(u,t)$, one could select the node having
the smallest dendrogram distance to the destination, or the deepest common
ancestor with it in the hierarchy. The resulting mechanism would parallel the
hyperbolic construction: the hierarchy would guide both the physical
shortest-path choice and the destination ordering.

More generally, the secondary criterion $\Psi$ could be derived from a graph
embedding, community structure, latent coordinates, spectral representations,
learned node embeddings, or application-specific notions of similarity. The
common objective would be to align shortest-path forwarding decisions with a
structural representation in which nearby destinations induce similar local
routing choices. If the same representation also supplies a compatible node
ordering, one may expect the resulting geometric or structural coherence to
be exposed as sequential regularity in the forwarding strings.

This viewpoint separates the proposed mechanism into two conceptually
independent layers:
\begin{equation}
    \text{shortest-path feasibility}
    \qquad+\qquad
    \text{structural preference}.
\end{equation}
The first is purely topological and guarantees hop-count optimality; the
second determines which of the equally valid shortest-path realizations is
preferred. Hyperbolic GCSP is therefore one concrete instance of a more
general design principle in which a latent structural representation is used
to organize an otherwise unconstrained shortest-path routing space.

The possibility of replacing hyperbolic distance by an embedding-free
structural metric is particularly attractive for networks for which reliable
hyperbolic coordinates are unavailable or expensive to obtain. It may also
allow the framework to be applied beyond strongly hyperbolic complex networks.
At present, however, these extensions remain hypotheses rather than validated
results. Determining which structural representations preserve the strong
interaction between path selection and destination ordering observed here is
an important direction for future work.

\subsection{Limitations and Practical Considerations}
\label{sec:discussion-limitations}

The present results should be interpreted within several methodological and
practical limitations. First, our experiments focus on synthetic hyperbolic
networks generated under controlled parameter settings. This choice is useful
because density and structural heterogeneity can be varied systematically,
allowing the role of shortest-path multiplicity to be isolated more clearly.
Nevertheless, synthetic ensembles cannot capture all structural properties of
real communication networks. Validation on empirically observed networks with
reliable hyperbolic embeddings is therefore an important next step, especially
to determine whether the strong interaction between geometry-aware
shortest-path selection and angular ordering persists under real-world
topological irregularities.

Second, the effectiveness of GCSP necessarily depends on the quality of the
structural information used to resolve shortest-path multiplicity. In the
present study, hyperbolic coordinates are available by construction and hence
provide an internally consistent representation of the latent geometry. In a
real network, coordinates would typically have to be inferred from the
observed topology, and embedding errors may reduce the correspondence between
geometric proximity and useful forwarding decisions. The shortest-path
guarantee itself is unaffected by such errors, because GCSP selects only from
the admissible shortest-path next-hop set, but the entropy-reduction benefit
may deteriorate if the embedding no longer captures the relevant structural
similarities.

A further consideration is computational cost. Our experimental pipeline first
constructs the complete set of admissible shortest-path next hops for all
node--destination pairs and subsequently applies the different selection
rules. Materializing this multi-valued forwarding representation can be
expensive for large networks and is primarily an offline design operation.
Importantly, however, this complexity does not carry over to packet
forwarding. Once GCSP has selected one next hop for each node--destination
pair, the resulting routing system is an ordinary deterministic single-next-hop
FIB and requires no per-packet geometric optimization or multipath decision.
Thus, the main computational burden lies in routing-system construction rather
than in the operational data plane.

The current formulation also considers connected, undirected, unweighted
graphs and exact minimum-hop routing. The same selection principle can
naturally be formulated for weighted shortest paths by replacing hop-count
distance with the corresponding shortest-path metric and defining admissible
next hops through the appropriate distance-decrease condition. Directed
networks, policy-constrained routing, and dynamically changing link metrics
introduce additional consistency requirements and have not been investigated
here. These extensions are conceptually compatible with the general design
principle but require separate analysis and experimental validation.

Tie breaking constitutes a smaller but relevant implementation detail.
GCSP requires a secondary deterministic rule whenever two admissible next hops
have exactly the same structural distance to the destination. Exact ties are
unlikely for continuously distributed hyperbolic coordinates, but they may
occur in finite-precision or inferred embeddings. The secondary rule should
therefore be specified explicitly in an implementation. Since it is invoked
only after the primary geometric criterion fails to distinguish alternatives,
we expect it to have limited influence in the present setting, although this
sensitivity has not been studied systematically.

Finally, the entropy measures used throughout the paper characterize the
regularity and information content of forwarding strings rather than the
memory footprint of a particular router implementation. Earlier work has
established a close connection between empirical entropy and attainable
compression bounds for sequential forwarding representations
\cite{korosi2020memory}, but a low value of $H_1$ should not be interpreted
as an immediate claim about a specific number of bytes saved in operational
hardware. Practical gains depend on the chosen compressed data structure,
indexing overhead, lookup requirements, update frequency, and the representation
of next-hop identifiers. Demonstrating end-to-end memory savings while
preserving high-speed lookup and update performance would therefore require a
separate implementation study.

These limitations do not affect the main structural observation of the present
work: shortest-path multiplicity creates a family of equally valid
minimum-hop forwarding systems, and secondary structural information can be
used to select among them without sacrificing shortest-path correctness. They
do, however, delimit the extent to which the quantitative entropy reductions
reported here can be transferred directly to operational networks.

% ================================================================
\section{Conclusion}
\label{sec:conclusion}
% ================================================================

This paper investigated shortest-path multiplicity as a latent design space
for deterministic hop-by-hop routing. Rather than treating non-unique
shortest paths merely as an ambiguity to be resolved by conventional
tie breaking, we explicitly expose the set of shortest-path-compatible next
hops and use this freedom to construct more orderly forwarding systems.
The proposed Greedy-Conform Shortest-Path (GCSP) rule selects, among all
admissible next hops, the one that is hyperbolically closest to the
destination. It therefore incorporates the geometric preference of greedy
navigation while preserving an exact minimum-hop guarantee.

Our experiments show that this additional degree of freedom can have a
pronounced effect on forwarding-string entropy. Geometry-aware shortest-path
selection already improves forwarding regularity on its own, but its strongest
effect appears when combined with angular node ordering. The two mechanisms
act on complementary dimensions: GCSP aligns the physical
destination-to-next-hop assignments with the latent geometry, while angular
ordering exposes this alignment as sequential regularity in the FIB. The
resulting first-order entropy can be substantially lower than that obtained
with either random direct shortest-path selection or conventional
ordering-induced tie breaking.

The ensemble experiments further indicate that the achievable gain is closely
related to the amount of shortest-path freedom provided by the network.
Increasing density produces richer shortest-path multiplicity and larger
ordering--GCSP interaction gain, while a complementary experiment at
approximately fixed mean degree shows that degree heterogeneity and core-heavy
organization can create similar additional routing freedom. These findings
suggest that the relevant resource is not simply the number of links, but the
set of equivalent minimum-hop forwarding alternatives induced by network
structure.

More broadly, the results support a view of shortest-path routing in which
shortest-path computation defines a family of valid forwarding systems rather
than a single predetermined one. This family can then be searched according
to secondary design objectives without sacrificing path optimality. In the
present work, hyperbolic geometry and forwarding entropy provide one concrete
realization of this principle, but the same idea may extend to other structural
representations and optimization objectives. Shortest-path multiplicity can
therefore be regarded not only as redundancy, but as an exploitable routing
resource for designing structured and potentially highly compressible
forwarding systems.

\bibliographystyle{unsrt}
\bibliography{references_completed}

\end{document}